\documentclass[fleqn,usenatbib]{mnras}
\usepackage{newtxtext,newtxmath}
\usepackage[T1]{fontenc}
\usepackage{graphicx}
\usepackage{amsmath}
\usepackage{booktabs}
\usepackage{array}
\usepackage{xcolor}
\hypersetup{hypertexnames=false}

\DeclareRobustCommand{\VAN}[3]{#2}
\let\VANthebibliography\thebibliography
\def\thebibliography{\DeclareRobustCommand{\VAN}[3]{##3}\VANthebibliography}

\newcommand{\msun}{\mathrm{M}_{\odot}}
\newcommand{\hMpc}{h^{-1}\mathrm{Mpc}}
\newcommand{\logmmin}{\log_{10} M_{\rm min}}
\newcommand{\logmone}{\log_{10} M_1}
\newcommand{\logmzero}{\log_{10} M_0}
\newcommand{\wtheta}{w(\theta)}
\newcommand{\nden}{n_g}
\newcommand{\sigmalogm}{\sigma_{\log M}}
\newcommand{\That}{\hat{T}}
\newcommand{\Jhat}{\hat{J}}
\newcommand{\phat}{\hat{p}}

\newcommand{\PaperNCells}{16}
\newcommand{\PaperNIndividualFits}{32}
\newcommand{\PaperNJointFits}{16}

\newcommand{\PaperNPPCBlockTests}{112}

\newcommand{\PaperPctNominalPPCFlags}{4.5}
\newcommand{\PaperPctIndividualNominalPPCFlags}{4.4}

\newcommand{\PaperTarpCurves}{96}
\newcommand{\PaperTarpTestCases}{500}

\newcommand{\PaperTarpMaxDeparture}{0.070}

\newcommand{\PaperMaxFieldShift}{2.85}

\newcommand{\PaperAlphaMedianMin}{0.93}
\newcommand{\PaperAlphaMedianMax}{1.24}
\newcommand{\PaperMminMedianMin}{11.40}
\newcommand{\PaperMminMedianMax}{12.68}
\newcommand{\PaperMminHalfWidthMin}{0.04}
\newcommand{\PaperMminHalfWidthMax}{0.09}

\newcommand{\PaperMoneMminOffsetMin}{0.8}
\newcommand{\PaperMoneMminOffsetMax}{1.1}
\newcommand{\PaperMoneMminRatioMin}{6}
\newcommand{\PaperMoneMminRatioMax}{12}

\newcommand{\PaperNDesignRows}{200--800k}

\newcommand{\PaperMaxSeedShiftAll}{0.25}
\newcommand{\PaperMedianSeedShiftAll}{0.05}

\newcommand{\PaperNBeams}{1600}

\newcommand{\PaperSigmaFitMOne}{0.19}
\newcommand{\PaperSigmaFitAlpha}{0.17}

\newcommand{\PaperVolumeFactorJoint}{3.6}
\newcommand{\PaperVolumeFactorCosmos}{2.6}
\newcommand{\PaperVolumeFactorXmm}{3.2}

\newcommand{\PaperVolumeFactorMin}{1.6}
\newcommand{\PaperVolumeFactorMax}{19}

\newcommand{\PaperDeltaHPercentileMedian}{52}

\newcommand{\PaperNDeltaHMocks}{100}

\newcommand{\PaperNFieldAgree}{8}
\newcommand{\PaperNAlphaBelowUnity}{5}

\newcommand{\PaperTruncationMax}{2.6}

\newcommand{\PaperTailMassShortMin}{5}
\newcommand{\PaperTailMassShortMax}{21}

\newcommand{\PaperNTailMixed}{5}
\newcommand{\PaperNTailPrior}{4}

\newcommand{\PaperTailMzeroHwMin}{0.1}
\newcommand{\PaperTailMzeroHwMax}{0.4}

\newcommand{\PaperBranchSepWnMin}{1.7}
\newcommand{\PaperBranchSepWnMax}{2.3}
\newcommand{\PaperBranchSepDDMin}{3.1}
\newcommand{\PaperBranchSepDDMax}{4.2}

\newcommand{\PaperShamRolloffMax}{1.0}
\newcommand{\PaperKnnRolloffMin}{0.7}

\newcommand{\PaperStylianouAlphaOffsetZAAbs}{0.28}
\newcommand{\PaperStylianouAlphaOffsetHighZAbs}{0.22}
\newcommand{\PaperStylianouShortAlphaOffsetZAAbs}{0.16}
\newcommand{\PaperStylianouShortAlphaOffsetHighZAbs}{0.08}
\newcommand{\PaperStylianouRMSOffsetAbs}{0.06}
\newcommand{\PaperStylianouMoneRMSOffsetAbs}{0.23}

\title[Galaxy--halo connection from $k$NN statistics]{Simulation-based inference of the galaxy--halo connection with $k$NN statistics in deep photometric
surveys}

\author[T. Yasin et al.]{
Tariq Yasin,$^{1}$\thanks{E-mail: tariq.yasin@physics.ox.ac.uk}
Matt J. Jarvis,$^{1,2}$
and Natalia Stylianou$^{1}$
\\
$^{1}$Astrophysics, University of Oxford, Denys Wilkinson Building, Keble Road, Oxford, OX1 3RH, UK\\
$^{2}$Department of Physics and Astronomy, University of the Western Cape, Bellville 7535, South Africa
}

\date{}
\pubyear{2026}

\begin{document}
\label{firstpage}
\pagerange{\pageref{firstpage}--\pageref{lastpage}}
\maketitle

\begin{abstract}
Given an assumed cosmology and structure formation model, the galaxy--halo connection can be inferred from galaxy clustering. Modern analyses must increasingly incorporate beyond-two-point statistics, photometric-redshift uncertainties, complex survey masks and cosmic variance to achieve the required precision and accuracy, but these often render the likelihood intractable. We therefore develop a catalogue-level simulation-based inference framework. We populate $N$-body lightcones with a halo occupation distribution (HOD), assign the mock galaxies redshift bins from the population scatter between true and photometric redshift, and pass them through the survey mask. A neural posterior estimator then learns the posterior of the HOD parameters from the angular two-point function, projected $k$-nearest-neighbour ($k$NN) distributions and number density, measured exactly as on the catalogue data. We apply the framework to the deep COSMOS and XMM--LSS fields in four redshift bins over $0.25<z<1.5$, fitting each field separately and then one HOD to both. Adding the $k$NN statistics shrinks the posterior volume in all fits, by a median factor of \PaperVolumeFactorJoint{} in the joint survey fits, consistent with the gain in mocks. The $k$NN statistics add information mainly on the satellite parameters: in the samples with the lowest stellar-mass thresholds they measure the halo mass below which no satellite galaxies are hosted, which the angular clustering and number density alone barely constrain. Because the galaxy--halo connection model and the summary statistics enter only through the simulator, either can be replaced without changing the inference method. The framework can be applied directly to the deep fields of \emph{Euclid} and LSST.
\end{abstract}


\section{Introduction}
\label{sec:intro}

Given a cosmological model, the masses of the dark matter haloes that host galaxies may be inferred from the clustering of galaxies. Two frameworks (and their hybrids) are commonly deployed. The halo occupation distribution
\citep[HOD;][]{peacockHaloOccupationNumbers2000, seljakAnalyticModelGalaxy2000, scoccimarroHowManyGalaxies2001, berlindHaloOccupationDistribution2002, berlindHaloOccupationDistribution2003, coorayHaloModelsLarge2002, kravtsovDarkSideHalo2004} specifies the probability $P(N|M)$ that a halo of mass $M$ hosts $N$
galaxies of a given type, and predicts the galaxy correlation function by
combining this occupation with the halo mass function and halo clustering.
Subhalo abundance matching
\citep[SHAM;][]{valeLinkingHaloMass2004, conroyModelingLuminosityDependentGalaxy2006, shankarNewRelationshipsGalaxy2006} instead assigns
galaxies to haloes and subhaloes by rank-ordering a halo property against a
galaxy property, reproducing the clustering of local samples with few or no free
parameters \citep{mosterConstraintsRelationshipStellar2010, guoHowGalaxiesPopulate2010, reddickConnectionGalaxiesDark2013}. Both have been fitted to the clustering of
spectroscopic samples \citep{zhengGalaxyEvolutionHalo2007, zehaviGalaxyClusteringCompleted2011} and photometric samples \citep{mccrackenProbingGalaxyhaloConnection2015, hatfieldGalaxyhaloConnectionVIDEO2016, ishikawaSubaruHSCGalaxy2020, shuntovCOSMOS2020CosmicEvolution2022, stylianouConnectionMassiveGalaxies2026}, including jointly with galaxy--galaxy lensing \citep{leauthaudTheoreticalFrameworkCombining2011, leauthaudNewConstraintsEvolution2012, couponGalaxyHaloConnectionJoint2015, dvornikKiDS1000CombinedHaloModel2023}.
The galaxy--halo connection they yield is both an important empirical constraint on galaxy evolution and an important input for cosmological inference from galaxy surveys \citep[for a review, see][]{wechslerConnectionGalaxiesTheir2018a}.

Neither framework, in its most basic form, reproduces galaxy clustering at the
precision now demanded \citep{hadzhiyskaLimitationsBasicHOD2020a, hadzhiyskaExtensionsModelsGalaxy2021}. Halo occupation
depends on properties other than halo mass --- formation history, concentration
and local environment --- a dependence established over the past decade in
abundance matching
\citep{hearinDarkSideGalaxy2013, chaves-monteroSubhaloAbundanceMatching2016, lehmannConcentrationDependenceGalaxyHalo2017, contrerasCosmologicalDependenceHalo2021, contrerasConsistentClusteringLensing2023} and
since traced through the occupation itself, in the decorated HOD \citep{hearinIntroducingDecoratedHODs2016} and its extensions \citep{yuanEvidenceGalaxyAssembly2021, yuanAbacusHODHighlyEfficient2022}. Orphan
satellites require explicit treatment once their subhaloes fall below the
resolution limit \citep{mosterGalacticStarFormation2013}; subhalo merger and
disruption rates must likewise be calibrated \citep{behrooziAverageStarFormation2013},
because unresolved satellites affect small-scale clustering
\citep{behrooziComprehensiveAnalysisUncertainties2010}. Galactic conformity---the
correlated properties of neighbouring galaxies at fixed halo mass, detected
in deep photometric fields through cross-correlations
\citep{hatfieldEnvironmentalQuenchingGalactic2017}---and the scatter between
galaxy and halo properties \citep{reddickConnectionGalaxiesDark2013} also
change the predicted clustering. Each of these is simplest to impose on an explicit mock
catalogue and awkward to include in an analytic two-point projection.

Moreover, higher-order statistics are increasingly used to extract small-scale information present in the data. Nearest-neighbour \citep[$k$NN;][]{banerjeeNearestNeighbourDistributions2021, banerjeeCosmologicalCrosscorrelationsNearest2021, banerjeeModellingNearestNeighbour2022, chandModellingKNNCDFsBiased2026},
marked \citep{whiteMarkedCorrelationFunction2016} and
wavelet statistics \citep{valogiannisOptimalEstimationCosmological2022} recover clustering
information two-point statistics miss \citep{wangDetectionSpatialClustering2022, yuan2DKthNearest2023a}.
For the galaxy--halo connection specifically, local count statistics such as
counts-in-cylinders and counts-in-cells have constrained satellite
occupations in spectroscopic samples well beyond what the two-point function
delivers \citep{reidConstrainingLRGHalo2009, wangHowOptimallyConstrain2019,
wangEvidenceGalaxyAssembly2022, pearlDESIOnePercentSurvey2024}, and joint
multi-statistic fits have exposed model failures that a two-point fit conceals
\citep{sinhaAccurateModellingGalaxy2018, szewciwAccurateModelingGalaxy2022}.
These statistics have no analytic prediction that includes a survey's redshift selection, mask and field-to-field variance, so they must be measured on mock catalogues. Their sampling
distributions are non-Gaussian,
correlated and hard bounded, so a Gaussian likelihood with an estimated
covariance is a poor default, and is known to bias halo occupation parameters
when applied to low-count statistics \citep{hahnLikelihoodNonGaussianityLargeScale2019}. 

Catalogue-level forward models populate simulated haloes or particles with
galaxies and measure summary statistics on the result, so that survey masks,
selection and statistics without analytic predictions are modelled as in the
data. \textsc{AbacusHOD} \citep{yuanAbacusHODHighlyEfficient2022} does so fast
enough to sample the galaxy--halo connection directly, and has been applied to
the redshift-space correlation functions of BOSS and eBOSS with an explicit
Gaussian likelihood. Where an explicit likelihood is intractable, simulation-based
inference can be used to learn the posterior from the simulations themselves
\citep{cranmerFrontierSimulationBasedInference2020, alsingFastLikelihoodFreeCosmology2019, jeffreyLikelihoodFreeInferenceNeural2021, coleFastCredibleLikelihoodFree2022}.
\textsc{SimBIG} \citep{hahnForwardModelingApproach2023,
hahnCosmologicalConstraintsNonGaussian2024} trains a neural density estimator
on summary statistics of such mocks to infer cosmological and HOD parameters
jointly from BOSS. Closest to this work,
\citet{yuanFullForwardModel2023} forward-modelled the two-point function and
$k$NN distributions on AbacusSummit lightcones with survey masks and
redshift selection, and tested HOD inference with an emulated Gaussian likelihood
on a mock spectroscopic sample.

Here we combine catalogue-level forward modelling with simulation-based inference for deep photometric surveys, where \emph{Euclid} and LSST
\citep{euclidcollaborationEuclidOverviewEuclid2025, ivezicLSSTScienceDrivers2019} will make the next generation of clustering
measurements. Our method is especially suited to their deep, small-area fields, in which
cosmic variance must be marginalised over and the survey mask modelled. We therefore build mocks that include the survey's observational effects (rather
than correcting those effects out of the data), and extract summary statistics from mocks and data with identical procedures. A neural posterior estimator trained on these mocks then returns the HOD posterior without an explicit likelihood.

Forward modelling photometric redshifts commensurably with the observations
is a central difficulty. In the deep fields, where complete spectroscopy is
impractical, redshifts are primarily photometric \citep[for a review,
see][]{salvatoManyFlavoursPhotometric2019}: surveys report a per-object posterior $p(z)$ for each
galaxy's true redshift rather than a redshift itself
\citep{ilbertCOSMOSPhotometricRedshifts2009, laigleCOSMOS2015CatalogExploring2016, weaverCOSMOS2020PanchromaticView2022},
and discarding the distributions for point estimates measurably biases angular
clustering in narrow bins \citep{asoreyGalaxyClusteringPhotometric2016}. Conventional analyses estimate the
true-redshift distribution $N(z)$ of an observed sample --- by stacking the
object posteriors \citep{malzHowObtainRedshift2022}, reweighting a spectroscopic subsample
\citep{limaEstimatingRedshiftDistribution2008, hildebrandtKiDS450CosmologicalParameter2017}, or cross-correlating with spectroscopic
tracers \citep{newmanCalibratingRedshiftDistributions2008, menardClusteringBasedRedshiftEstimation2013, newmanPhotometricRedshiftsNextGeneration2022} --- and project a clustering
model through it, usually with Limber's approximation
\citep[e.g.][]{couponGalaxyHaloConnectionJoint2015, mccrackenProbingGalaxyhaloConnection2015, hatfieldGalaxyhaloConnectionVIDEO2016, ishikawaSubaruHSCGalaxy2020}. The $N(z)$ approach cannot be used for $k$NN statistics, which are measured with each galaxy either in or out of the bin. What a discrete mock needs instead is the
probability $p(\mathrm{redshift\ bin}\,|\,z)$ that a galaxy at true redshift
$z$ is assigned to each redshift bin (the \emph{transfer function}). We obtain this from the ensemble of object
posteriors, by stacking them by bin and normalising over bins at fixed true
redshift (Sec.~\ref{ssec:photoz}).

We demonstrate the framework on COSMOS \citep{scovilleCosmicEvolutionSurvey2007, koekemoerCOSMOSSurveyHubble2007}
and XMM--LSS, two deep fields with matched depth and
selection. We generate our halo lightcones from the Uchuu $N$-body simulation
\citep{ishiyamaUchuuSimulationsData2021}, and as our summary statistics use the
angular two-point function, the random--data and data--data $k$NN distributions
\citep{banerjeeNearestNeighbourDistributions2021,
banerjeeCosmologicalCrosscorrelationsNearest2021,
banerjeeModellingNearestNeighbour2022, wangDetectionSpatialClustering2022,
yuan2DKthNearest2023a, yuanFullForwardModel2023} and the galaxy number count, all measured in \PaperNCells{} redshift/stellar mass threshold cells over $0.25<z<1.5$. Field-to-field variance is marginalised over by drawing many mock fields, in
place of the approximate integral-constraint correction usually applied to
$\wtheta$ in pencil-beam analyses \citep{rocheAngularCorrelationFunction1999}. Related conventional-HOD
analyses include UltraVISTA/COSMOS
\citep{mccrackenProbingGalaxyhaloConnection2015}, VIDEO/XMM--LSS
\citep{hatfieldGalaxyhaloConnectionVIDEO2016}, COSMOS2020
\citep{shuntovCOSMOS2020CosmicEvolution2022} and S26
(\citealt{stylianouConnectionMassiveGalaxies2026}). We compare the inferred
occupations with S26 and measure the incremental information supplied by the
$k$NN components.

The paper is organised as follows. Sec.~\ref{sec:data} describes the
data and simulations, and Sec.~\ref{sec:methods} the forward model and
inference. Sec.~\ref{sec:results} presents the results.
Sec.~\ref{sec:discussion} discusses the implications, caveats and outlook, and Sec.~\ref{sec:conclusions} concludes.
Throughout, $\log$ has base 10, masses are in $\msun$ or $h^{-1}\msun$ as noted,
and we assume a flat $\Lambda$CDM cosmology with $\Omega_{\rm m}=0.3089$ and
$h=0.6774$, matching Uchuu.

\section{Data and simulations}
\label{sec:data}

\subsection{COSMOS and XMM--LSS galaxies}
\label{ssec:cosmos}

\begin{figure*}
\includegraphics[width=\textwidth]{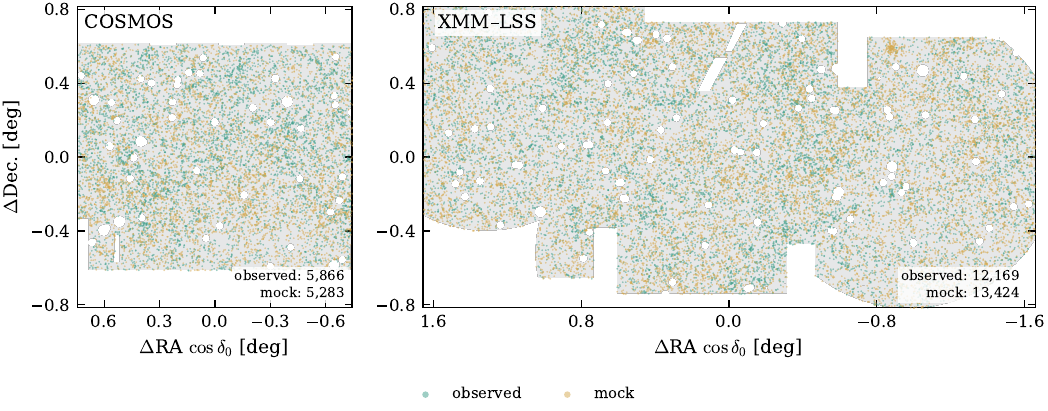}
\caption{The COSMOS (left) and XMM--LSS (right) footprints after masking (grey, with bright-star and edge holes in white), with the observed galaxies (teal) and one mock realisation (gold) in the cell $0.75<z<1.00$, $\log_{10}M_\star>10.5$, and their counts. The mock uses one Uchuu lightcone, one realisation of the HOD at a representative point of the shared-HOD posterior and one draw of the observed redshift.}
\label{fig:fields}
\end{figure*}

We analyse two deep photometric fields:
COSMOS, over the contiguous
$\sim1.5^{\circ}\times1.2^{\circ}$ UltraVISTA
field,\footnote{\url{https://cosmos.astro.caltech.edu}} and XMM--LSS, over
the VIDEO footprint. After masking, the effective areas are
$\simeq1.7$ and $\simeq4.3$$\,\mathrm{deg}^2$
(Fig.~\ref{fig:fields}). The full imaging, photometry, star--galaxy separation
and masking behind both catalogues are described in S26, and in the COSMOS2020
\citep{weaverCOSMOS2020PanchromaticView2022} and VIDEO
\citep{jarvisVISTADeepExtragalactic2013} survey papers.

Each galaxy has a full redshift probability distribution $p(z)$, a point
redshift $Z_{\rm BEST,\,peak}$ (the mode of the photometric redshift PDF), and an observed stellar mass $M_\star$. In both
fields the photometric redshifts are the hybrid estimates of
\citet{hatfieldHybridPhotometricRedshifts2022}. These combine \textsc{LePhare} \citep{arnoutsMeasuringModellingRedshift1999, ilbertAccuratePhotometricRedshifts2006} template fits and \textsc{GPz} \citep{almosallamSparseGaussianProcess2016, almosallamGPzNonstationarySparse2016} machine-learning predictions
combined through a hierarchical Bayesian model \citep{duncanPhotometricRedshiftsNext2018}, and are validated
against spectroscopic redshifts to an outlier fraction of a few per cent.
Sources without a hybrid estimate have \textsc{LePhare}-only PDFs. More than $98$ per cent of the galaxies in our samples have hybrid PDFs. We select threshold samples in stellar mass (a galaxy enters a sample if its stellar mass exceeds $M_\star^{\rm thr}$) and we bin in redshift using the photometric $Z_{\rm BEST,\,peak}$ point estimate (including for galaxies with spectroscopic redshifts, which also keep their photometric PDFs). The angular selection
function is each field's bright-star and edge mask, and is applied identically to
galaxies, random catalogues and the mock catalogues (Sec.~\ref{ssec:summary}).

\begin{table*}
\centering
\caption{The sixteen matched analysis cells: observed-redshift range, stellar-mass threshold, and the galaxy count and comoving number density in each field ($N_{\rm C}$, $n_{g,{\rm C}}$ for COSMOS; $N_{\rm X}$, $n_{g,{\rm X}}$ for XMM--LSS), with densities in $(h^{-1}{\rm Mpc})^{-3}$ computed in each field's own exact-mask volume (the same mask defines the data, mock, query-point, random and volume selections). The last column is the uniform prior range of $\log_{10}M_{\rm min}$ in $h^{-1}{\rm M}_\odot$. Thresholds within a redshift bin are nested, so their samples share galaxies.}
\label{tab:samples}
\begin{tabular}{llrrrrc}
\hline
$z$ range & $\log_{10}M_\star^{\rm thr}$ & $N_{\rm C}$ & $\log_{10}n_{g,{\rm C}}$ & $N_{\rm X}$ & $\log_{10}n_{g,{\rm X}}$ & $\log_{10}M_{\rm min}$ prior \\
\hline
0.25--0.50 & 9.50 & 8527 & -1.60 & 16881 & -1.70 & $[11.00,\,12.50]$ \\
0.25--0.50 & 10.00 & 4940 & -1.84 & 9607 & -1.95 & $[11.00,\,12.75]$ \\
0.25--0.50 & 10.25 & 3451 & -1.99 & 6650 & -2.11 & $[11.25,\,13.00]$ \\
0.25--0.50 & 10.50 & 2057 & -2.22 & 3915 & -2.34 & $[11.25,\,13.25]$ \\
0.25--0.50 & 10.75 & 979 & -2.54 & 1824 & -2.67 & $[11.75,\,13.50]$ \\
0.50--0.75 & 9.50 & 15375 & -1.66 & 32648 & -1.73 & $[10.75,\,12.50]$ \\
0.50--0.75 & 10.00 & 8297 & -1.93 & 18571 & -1.98 & $[11.00,\,12.75]$ \\
0.50--0.75 & 10.25 & 5451 & -2.11 & 12503 & -2.15 & $[11.25,\,13.00]$ \\
0.50--0.75 & 10.50 & 3009 & -2.37 & 7268 & -2.38 & $[11.25,\,13.25]$ \\
0.50--0.75 & 10.75 & 1264 & -2.74 & 3176 & -2.74 & $[11.50,\,13.50]$ \\
0.75--1.00 & 10.00 & 14193 & -1.86 & 28559 & -1.96 & $[10.75,\,12.75]$ \\
0.75--1.00 & 10.25 & 9723 & -2.02 & 19944 & -2.11 & $[11.00,\,12.75]$ \\
0.75--1.00 & 10.50 & 5866 & -2.24 & 12169 & -2.33 & $[11.00,\,13.00]$ \\
0.75--1.00 & 10.75 & 2776 & -2.57 & 5861 & -2.65 & $[11.50,\,13.25]$ \\
0.75--1.00 & 11.00 & 966 & -3.03 & 1971 & -3.12 & $[11.75,\,13.50]$ \\
1.00--1.50 & 10.50 & 7809 & -2.55 & 18054 & -2.58 & $[11.50,\,13.00]$ \\
\hline
\end{tabular}
\end{table*}

The \PaperNCells{} cells analysed here (Table~\ref{tab:samples}) span four redshift
bins, $0.25<z<0.50$, $0.50<z<0.75$, $0.75<z<1.00$ and $1.00<z<1.50$, and
stellar-mass thresholds from $\log_{10}(M_\star/\msun)=9.5$ to $11.0$. The
thresholds and bin edges match cells of the S26 grid, so the two analyses can
be compared cell by cell, and they sit above the redshift-dependent
stellar-mass completeness limits derived for these catalogues by S26, which
follow the shallower XMM--LSS depth. Table~\ref{tab:samples} lists the sample sizes and number densities.

\subsection{Uchuu lightcones}
\label{ssec:lightcones}

The halo catalogues are drawn from the Uchuu simulation \citep{ishiyamaUchuuSimulationsData2021}, a
$2\,h^{-1}$Gpc box of $12800^3$ particles in the Planck2015 cosmology \citep{planckcollaborationPlanck2015Results2016}, with haloes identified by \textsc{Rockstar} and merger trees by
\textsc{ConsistentTrees} \citep{behrooziRockstarPhaseSpaceTemporal2013, behrooziGravitationallyConsistentHalo2013}. We use
the \textsc{RockstarExtended} catalogues at
snapshots $z=0.14,\,0.36,\,0.63,\,0.86,\,1.22,\,1.77$ and $2.31$, each representing a
true-redshift shell. From each snapshot we cut rectangular volumes whose transverse size matches the field at the shell's central distance, converting comoving positions
to sky coordinates and observed redshifts. The volumes from different snapshots are stitched into lightcones spanning the full redshift range required, so that a mock
observed sample is built from the mixture of true redshifts with scattering between shells.\footnote{Galaxies whose true redshift lies outside the snapshot shells are absent from the mocks. They make up a median of $1.2$ and at most $5.3$ per cent of the expected galaxies in a cell. Omitting them biases the mock $n_g$ and $\wtheta$ by less than the scatter between posterior-predictive mocks, which is $\simeq10$ per cent in $n_g$ and $15$--$50$ per cent in $\wtheta$.}

We generate \PaperNBeams{} lightcones per field. Each takes from each snapshot the volume within the field of view, cut from the box with its line of sight along the $z$ axis, or along $x$ or $y$ where the box holds too few non-overlapping volumes along $z$. These rotated volumes overlap others viewed along $z$, and are needed only in the highest-redshift snapshots, mostly for the larger XMM--LSS field. We train the neural posterior estimator (Sec.~\ref{ssec:npe}) on ninety per cent of the lightcones, the training lightcones, and keep the other ten per cent, the test lightcones, to test it. The networks partly learn the lightcones they are trained on, so all tests of the fits use the test lightcones. In XMM--LSS the test lightcones at $z\gtrsim1$ view volume that training lightcones also view. Each simulation populates one lightcone from the pool with one random
realisation of the HOD and measures the summary statistics on it, as for a
single observed field. The training set therefore samples the field-to-field
(cosmic) variance and the random scatter of the HOD at each parameter point,
rather than averaging over them. Fig.~\ref{fig:fields} shows one such simulation for each field next to the observed galaxies.

We use a public Uchuu halo catalogue, which contains haloes with $M_{200c}>10^{11}\,h^{-1}\msun$, or $\simeq300$ particles. At the lowest stellar-mass thresholds the host haloes approach this limit. Refits using the full \textsc{RockstarExtended} catalogues down to $200$ particles show that cells with $\log_{10}M_\star\le9.25$ thresholds at $z<1$ are sensitive to it, and we exclude them. In the two $\log_{10}M_\star>9.5$ cells at $z<0.75$ the posteriors place $\sim$5--10 per cent of centrals in haloes below the limit, and more at large $\sigmalogm$, so the model there is slightly truncated by the halo catalogue limit.

Halo masses are in $h^{-1}\msun$ and comoving distances in $\hMpc$, with the Uchuu $h=0.6774$.
Observed stellar masses are the catalogue values, fitted under $h=0.7$, and enter only as the label that defines a sample, and never as a physical mass in
the inference. We leave them unconverted so that the thresholds match
those of S26 to aid comparison of our respective methods (Sec.~\ref{ssec:comparison}).

\section{Forward model and inference}
\label{sec:methods}

\begin{figure*}
\includegraphics[width=\textwidth]{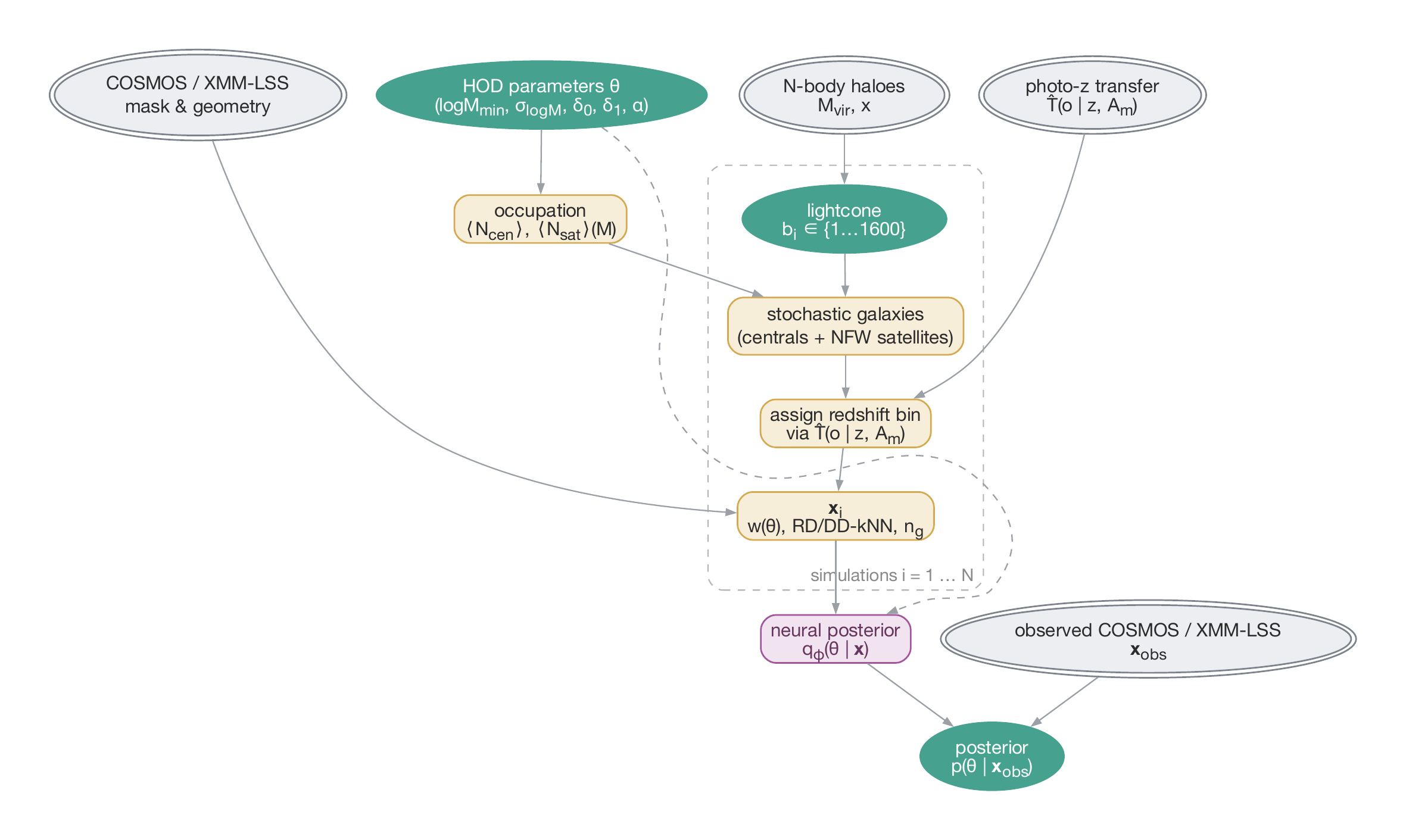}
\caption{The forward model as a probabilistic graphical model. Grey double-outlined nodes are fixed or observed inputs, teal nodes random variables, gold boxes the steps of each simulation and the purple box the neural density estimator. Each simulation, enclosed by the dashed box, populates one lightcone $b_i$ with the HOD, assigns each galaxy a redshift bin through the transfer function $\That(o\,|\,z,A_m)$ of Sec.~\ref{ssec:photoz} and measures the masked summary statistic $\mathbf{x}_i$. The dashed arrow marks the pairs of $\theta$ and $\mathbf{x}_i$ on which the estimator $q_\phi(\theta\,|\,\mathbf{x})$ is trained, and the trained estimator is evaluated at the observed statistic $\mathbf{x}_{\rm obs}$. For the shared-HOD fit the summary statistics of the two fields are concatenated.}
\label{fig:dag}
\end{figure*}

Our goal is the posterior $p(\theta\,|\,\mathbf{x}_{\rm obs})$ of the HOD
parameters $\theta$ given the observed summary statistic $\mathbf{x}_{\rm obs}$. We
obtain it by simulating $\mathbf{x}$ for many values of $\theta$ and training a neural density estimator on these simulations to return the distribution of $\theta$ given $\mathbf{x}$. The generative structure of the model is shown in Fig.~\ref{fig:dag}. Each simulation draws $\theta$, populates a lightcone with the HOD (Sec.~\ref{ssec:hod}), assigns each galaxy a redshift bin through the photometric-redshift transfer function (Secs~\ref{ssec:photoz} and \ref{ssec:summary}), applies the field mask and measures the angular two-point function, the $k$NN distributions and the number density (Sec.~\ref{ssec:summary}). 

\subsection{Effective halo occupation}
\label{ssec:hod}

We adopt the five-parameter Zheng occupation \citep{zhengTheoreticalModelsHalo2005, zhengGalaxyEvolutionHalo2007}.
Throughout, $M$ is the halo virial mass, the mass the
\textsc{Rockstar} catalogues report alongside the virial radius used to place
satellites. The mean central occupation of a halo of mass $M$ is
\begin{equation}
\langle N_{\rm cen}\rangle(M) = \frac{1}{2}\left[1 +
\mathrm{erf}\!\left(\frac{\log_{10}M - \logmmin}{\sigmalogm}\right)\right],
\label{eq:ncen}
\end{equation}
a step at the characteristic mass $M_{\rm min}$ softened by the scatter
$\sigmalogm$ between galaxy and halo mass. The mean satellite occupation is a
power law with a cut-off,
\begin{equation}
\langle N_{\rm sat}\rangle(M) = \langle N_{\rm cen}\rangle(M)
\left(\frac{M-M_0}{M_1}\right)^{\alpha}, \qquad M>M_0,
\label{eq:nsat}
\end{equation}
where $M_0$ is the mass below which haloes host no satellites, $M_1$ sets the
normalisation (roughly one satellite per halo of mass $M_1$), $\alpha$ is the
power-law slope, and the leading $\langle N_{\rm cen}\rangle$ imposes the
condition that satellites occupy only haloes with a central. Table~\ref{tab:hod}
summarises the five parameters.

\begin{table}
\centering
\caption{The five parameters of the Zheng occupation
(Eqs~\ref{eq:ncen}--\ref{eq:nsat}) and their priors. Masses are halo virial
masses in $h^{-1}M_\odot$. The priors on $\logmzero$ and $\logmone$ are uniform in the offsets $\delta_0=\logmmin-\logmzero$ and $\delta_1=\logmone-\logmmin$ of Eq.~(\ref{eq:delta}), which we sample. The
$\logmmin$ prior varies by sample (Sec.~\ref{ssec:priors}); its total range across the \PaperNCells{} cells is $[10.75,13.50]$.}
\label{tab:hod}
\begin{tabular}{@{}l >{\raggedright\arraybackslash}p{2.75cm} >{\raggedright\arraybackslash}p{2.85cm}@{}}
\hline
Parameter & Prior & Meaning \\
\hline
$\log_{10}M_{\rm min}$ & $\mathcal{U}$, per sample & halo mass at which half
  of haloes host a central \\
$\sigma_{\log M}$ & $\mathcal{U}[0.03,0.65]$ & width of the central
  transition (galaxy--halo mass scatter) \\
$\log_{10}M_0$ & $[\logmmin-5.5,$\newline$\phantom{[}\logmone)$ & halo mass below which no
  satellites are hosted \\
$\log_{10}M_1$ & $[\logmmin+0.2,$\newline$\phantom{[}\logmmin+2.75]$ & normalisation mass
  ($\sim$~one satellite per halo) \\
$\alpha$ & $\mathcal{U}[0.4,1.7]$ & power-law slope of the satellite
  occupation \\
\hline
\end{tabular}
\end{table}

We fit one HOD model to each sample, defined by its observed-redshift bin and
stellar-mass threshold. This HOD populates haloes at all true redshifts, and the
transfer function then assigns each galaxy an observed bin
(Sec.~\ref{ssec:summary}). It is an \emph{effective}
HOD in two senses: it absorbs any redshift evolution within the bin, and it
describes the sample as selected by observed rather than true stellar mass,
so the occupation parameters partly absorb the scatter between the two.

Given $\theta$, each host halo (identified by \texttt{upid}$=-1$) is assigned a
central with probability $\langle N_{\rm cen}\rangle$. Haloes hosting a central and with $M>M_0$ are then assigned a Poisson number of
satellites with mean $[(M-M_0)/M_1]^{\alpha}$. Satellites are placed on the
halo's \textsc{Rockstar} position with radial offsets drawn from an NFW
profile \citep{navarroStructureDarkMatter1996, navarroUniversalDensityProfile1997} truncated at the virial radius, at each host's own Klypin
concentration, which \textsc{Rockstar} \citep{behrooziRockstarPhaseSpaceTemporal2013} computes from its $V_{\rm max}$ and virial mass \citep{klypinDarkMatterHalos2011}. Because
concentration correlates with a halo's assembly history, satellite placement
varies with that history, while the occupation numbers of
Eqs~(\ref{eq:ncen})--(\ref{eq:nsat}) remain functions of mass alone.
Satellites inherit the host velocity, without an internal dispersion or velocity bias, whose effect on redshift is negligible next to the photometric-redshift scatter (Sec.~\ref{ssec:summary}). The population step is
stochastic, so a given $\theta$ maps to a distribution of mock catalogues.

For the inference we use the transformed parameters \begin{equation}
\logmzero = \logmmin - \delta_0, \qquad \logmone = \logmmin + \delta_1,
\label{eq:delta}
\end{equation}
with $\delta_1\geq0.2$ and $\delta_0>-\delta_1$, so that the sampled vector is
$\theta=(\logmmin,\sigmalogm,\delta_0,\delta_1,\alpha)$. This enforces $M_{\rm min}<M_1$ and $M_0<M_1$, as in S26. We allow a cut-off above $M_{\rm min}$ because satellites above a stellar-mass threshold may require hosts more massive than those in which centrals enter the sample.

\subsection{Photometric-redshift transfer function}
\label{ssec:photoz}

Photometric-redshift scatter moves galaxies across the boundaries of a redshift
selection. A catalogue-level forward model needs that scattering as an
operator acting on individual mock galaxies. The object PDFs $p_g(z)$ do not
supply this directly, as each is a posterior for one galaxy's true redshift rather than an error kernel.

Instead a probabilistic mapping from true to observed redshift for the population can be built from the ensemble of photo-z PDFs. Let $A_m$ be the parent selection for
observed stellar-mass threshold $m$ (i.e. the field mask, the catalogue-quality
cuts and the stellar mass threshold). We assign each galaxy to its $Z_{\rm BEST,\,peak}$
bin, with a further bin for galaxies falling in none of the analysis bins so
that each galaxy is in exactly one bin: $S_o(g)=1$ if galaxy $g$ is in redshift bin
$o$, and zero otherwise. Stacking the photo-z PDFs of the galaxies in one
bin estimates that bin's redshift distribution,
\begin{equation}
\phat(z\,|\,o,A_m) \;=\; \frac{1}{N_{o}} \sum_{g\in A_m} S_o(g)\, p_g(z),
\label{eq:stacked}
\end{equation}
with $N_o$ the number of galaxies in bin $o$, and hats marking
estimates from the finite catalogue and the supplied PDFs. This is the usual
way an $N(z)$ is estimated for a photometric bin, and is consistent only when
the PDFs are calibrated population posteriors
\citep[e.g.][]{malzHowObtainRedshift2022}. The stack treats each galaxy's redshift as independent of the others' given its own photometry. It also assumes that the bin assignment and parent selection depend only on each galaxy's photometry so that conditioning on them leaves $p_g(z)$ unchanged.

We need the opposite conditioning: the transfer function $T(o\,|\,z,A_m)$, the
probability that a galaxy whose true redshift is $z$ is assigned to bin $o$.
Normalising the same stack by the whole parent sample instead of by
$N_o$ gives the joint distribution of redshift bin and true redshift,
\begin{equation}
\Jhat(o,z\,|\,A_m) \;=\; \frac{1}{N_{A}} \sum_{g\in A_m} S_o(g)\, p_g(z)
,
\label{eq:joint}
\end{equation}
with $N_A$ the number of galaxies in $A_m$. Dividing by the estimated
redshift distribution of the parent sample, $\sum_{o'}\Jhat(o',z\,|\,A_m)$, then
gives the transfer function,
\begin{equation}
\That(o\,|\,z,A_m) \;=\; \Jhat(o,z\,|\,A_m)\,\Big/\,
                         \sum_{o'}\Jhat(o',z\,|\,A_m).
\label{eq:transfer}
\end{equation}
Here $\That\to T$ in the large-sample limit
when the PDFs are calibrated population posteriors for the selected samples.

Writing the idealised posterior as $p_g(z)=L(d_g\,|\,z)\,\pi(z)/Z_g$ --- likelihood $L$ times the redshift prior
$\pi$, with normalisation
$Z_g=\int L(d_g\,|\,z')\,\pi(z')\,\mathrm{d}z'$ --- the explicit factor
$\pi(z)$ multiplies numerator and denominator of Eq.~(\ref{eq:transfer}) alike and cancels. The transfer function
therefore does not inherit the redshift prior assumed by the photo-$z$ code directly, as a stacked $N(z)$ does. 

The
\citet{hatfieldHybridPhotometricRedshifts2022} hybrid photometric redshifts are consensus posteriors
\citep{duncanPhotometricRedshiftsNext2018} designed to be calibrated
population posteriors for these samples, and we adopt them as such; Sec.~\ref{ssec:caveats} discusses this assumption. We build $\That$ separately for each field and threshold, population-averaged
over its parent sample. Repeated mock draws marginalise over the probabilistic assignment (alongside the HOD stochasticity and field-to-field variance).

\begin{figure*}
\includegraphics[width=\textwidth]{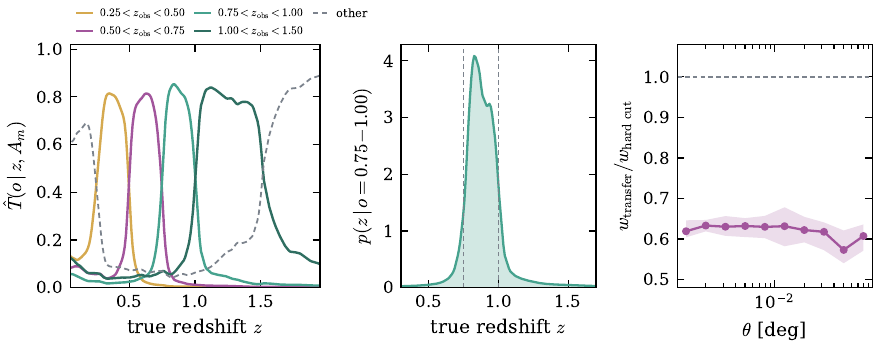}
\caption{The population photometric-redshift transfer function and its effect on the
observable, for the COSMOS $\log_{10}(M_\star/\msun)>9.5$ threshold. \emph{Left:} the
estimated transfer function $\That(o\,|\,z,A_m)$ --- the probability that a
galaxy at true redshift $z$ is assigned to each redshift bin --- for the four
analysis bins (colours) and the bin of all other galaxies (dashed). \emph{Middle:}
the implied true-redshift composition of the $0.75<z<1.00$ redshift bin, with
the nominal bin edges dashed. \emph{Right:} for the same bin, the
ratio of $\wtheta$ with galaxies selected through the redshift transfer function to
$\wtheta$ with a hard true-redshift cut, at fixed HOD. The band is the $68$ per cent range over $20$ realisations, each selected both ways, and the dashed line marks unity.}
\label{fig:transfer}
\end{figure*}

The transfer function is broad (Fig.~\ref{fig:transfer}). For the $0.75<z<1.00$ bin at the $\log_{10}(M_\star/\msun)>9.5$ threshold, a fifth of the posterior probability of its galaxies lies outside the nominal bin. At fixed occupation, selecting a mock through the transfer function rather than a true-redshift cut dilutes $\wtheta$ by $\simeq40$ per cent across the fitted angular range and raises the number density (Fig.~\ref{fig:transfer}, right). The dilution is several times the field-to-field scatter at every scale. A
photometric-redshift analysis that ignored this dilution would misattribute it
to a lower clustering amplitude and bias the inferred halo mass, so the
transfer function must enter the forward model. The transfer function conditions on true redshift alone, so stellar-mass leakage across the
threshold is not modelled. We discuss the effect of this approximation in Sec.~\ref{ssec:caveats}.

\subsection{Observed-bin assignment and summary statistics}
\label{ssec:summary}

Each mock galaxy inherits the position and velocity of its host halo, and
has the redshift
$z=z_{\rm cos}+(v_{\rm los}/c)(1+z_{\rm cos})$, combining the cosmological
redshift of its position in the lightcone with its line-of-sight peculiar motion.
Including the peculiar term matches the observed-frame redshift that the object
PDFs are posteriors for, although at $\Delta z\simeq0.002$ for
$500\,\mathrm{km\,s^{-1}}$ it is far below the typical photometric-redshift uncertainty, a $68$ per cent half-width of $\simeq0.035(1+z)$. That redshift is what enters the transfer function: we
assign each galaxy an observed bin by a categorical draw from
$\That(o\,|\,z_{\rm true},A_m)$ of Sec.~\ref{ssec:photoz}, reproducing the
photometric scattering in the mock. We then apply that field's angular mask and
compute, in each observed bin, the summary statistics that the data provide.

The fiducial summary statistic is the combination of three clustering probes and the number density.
The first is the angular two-point correlation function $\wtheta$ in nine
logarithmically-spaced bins over $0.0016^{\circ}<\theta<0.1^{\circ}$, estimated
with the \citet{landyBiasVarianceAngular1993} estimator against mask-matched randoms. We use $\mathrm{asinh}\,w$ in place of $w$, which behaves like $\log w$ at small separations, where $w>1$, but remains defined where noise makes $w$ negative at the largest separations. We exclude the innermost bin of S26, $0.001^{\circ}$--$0.0016^{\circ}$, and the $k$NN scale at $0.002^{\circ}$, which probes the same separations. The model fails the posterior-predictive check there (Appendix~\ref{app:ppcdetail}).

The second and third are nearest-neighbour distributions
\citep{banerjeeNearestNeighbourDistributions2021, banerjeeCosmologicalCrosscorrelationsNearest2021} in their projected form \citep{yuan2DKthNearest2023a}. For a set of query points, the projected
$k$NN cumulative distribution function is the fraction of query points whose
angular distance $d_k$ to their $k$th nearest sample galaxy is smaller than $\theta$;
we evaluate it for $k\in\{1,2,4,8,16\}$ at eleven scales from $0.003^{\circ}$ to
$0.23^{\circ}$. In the random--data (RD) mode the query points are $5000$
mask-matched randoms, so the statistic measures the distribution of empty space
and is sensitive to voids and to the full one-point density field. A hundred times more query points leave the posterior unchanged in the sparsest cell. In the
data--data (DD) mode every galaxy is a query point, and its $k$th neighbour excludes the galaxy itself. This weights the statistic towards overdense environments.
Together they contain clustering information the two-point function does not
capture \citep{wangDetectionSpatialClustering2022, yuan2DKthNearest2023a}. Both are computed with the same mask and
selection in mock and data, so mask edge effects are learned by the inference
rather than corrected analytically.

The use of $k$NN necessitates the observed-bin assignment of the mock (Sec.~\ref{ssec:photoz}), as a fractional galaxy has
no well-defined $k$th neighbour (cf. the weighting of each galaxy by its
probability of bin membership $\int_{\rm bin} p_g(z)\,dz$ that is standard procedure in $w(\theta)$ analyses). In our framework the photometric-redshift uncertainty is propagated by the
scatter randomly drawing bin assignments across simulations, which the inference marginalises over.

The summary vector for one simulation collects these single-field components
together with the number density $\log_{10}\nden$: nine $\wtheta$ bins, fifty-five
RD-$k$NN components, fifty-five DD-$k$NN components and one density, for $120$ in
total. The nearest-neighbour components need care at their endpoints. At each
angular scale $\theta$ we count the $m$ query points whose $k$th-neighbour
distance satisfies $d_k\leq\theta$, and the empirical CDF is the fraction
$m/n$, with $n=5000$ for RD and the sample's galaxy count for DD. Being a proportion, it is confined to $[0,1]$ with much of its
dynamic range compressed against the two ends, so we pass it through a logit, $\ln[p/(1-p)]$, which maps a proportion $p$ in $(0,1)$ onto the real line,
before training. At
large $k$ and small $\theta$ many realisations give $m=0$, and at large
$\theta$, $m=n$; the ordinary logit diverges at these point masses, so we instead use the empirical logit \citep{haldaneEstimationSignificanceLogarithm1956, anscombeEstimatingBinomialResponse1956, coxAnalysisBinaryData1970}
\begin{equation}
x = \mathrm{logit}\!\left[\frac{m+\tfrac{1}{2}}{n+1}\right],
\label{eq:jeffreys}
\end{equation}
which is finite at both endpoints. For DD the count $n$ varies with the
occupation, and is captured by the density component of the summary statistic.

The data vectors are strongly correlated across scale and $k$, with non-Gaussian marginals. The neural posterior estimator (Sec.~\ref{ssec:npe}) is trained on simulations that include all $120$
components together, so their correlations and count structure
enter the inference implicitly, through the simulated distribution rather
than through a written-down likelihood. For comparison we also constrain posteriors using only the ten-component
$\wtheta+\log_{10}\nden$ summary statistic.

Before training, each summary component is centred on its median, scaled by half the width of its central $50$ per cent and transformed with $\mathrm{asinh}$, with the centre and scale fitted on the training simulations only. Applied identically to simulations and data, this puts components that span very different ranges on a comparable scale without changing the information they contain.

\subsection{Neural posterior estimation}
\label{ssec:npe}

The network learns a conditional probability density $q(\theta\,|\,\mathbf{x})$: given a summary statistic $\mathbf{x}$, it returns a density over the HOD parameters $\theta$ that can be both evaluated at any $\theta$ and sampled. It is trained on the simulated pairs $(\theta_i,\mathbf{x}_i)$ by maximising the mean of $\log q(\theta_i\,|\,\mathbf{x}_i)$, which concentrates the density on the parameters that produced each simulated data vector, so that $q$ approximates the posterior. Evaluated at the observed summary statistic it gives the posterior of the data, and evaluated at held-out simulations it gives the log densities used in the calibration tests and the held-out gain of Appendix~\ref{app:calibration}. We use neural posterior estimation \citep[NPE;][]{papamakariosFastEfreeInference2016, greenbergAutomaticPosteriorTransformation2019} as implemented in the \textsc{sbi} package \citep{tejero-canteroSbiToolkitSimulationbased2020}; see \citet{hoLtUILIAllinOneFramework2024} for a pipeline implementing and benchmarking such estimators in astrophysics and cosmology. 

The density is represented by a masked autoregressive flow \citep[a normalising flow;][]{rezendeVariationalInferenceNormalizing2015, papamakariosMaskedAutoregressiveFlow2017}, a sequence of invertible transformations of a simple base distribution, which makes it exact to evaluate and cheap to sample. Each parameter is first mapped from its prior interval onto the real line by a logit transform, so the flow assigns probability only inside the prior bounds. For the full summary statistic a fully connected network, trained jointly with the flow, compresses the summary components to $32$ features, which the flow receives together with the $\wtheta+\log_{10}\nden$ components. This flow has eight transforms, each with $128$ hidden units. The $\wtheta+\log_{10}\nden$ flow used in Sec.~\ref{ssec:information} conditions on those components directly and is half as large.

Each flow is trained with the Adam optimiser \citep{kingmaAdamMethodStochastic2015} at a learning rate of $5\times10^{-4}$, until the mean $\log q$ on simulations from a tenth of the training lightcones stops improving. We train an ensemble of $20$ flows ($10$ from each of two training seeds) from different initialisations and average their densities to reduce sensitivity to any single fit \citep{hermansTrustCrisisSimulationBased2022}.

\subsection{Priors and simulation design}
\label{ssec:priors}

Priors are uniform in our sampled co-ordinates $\theta$. Four parameters share fixed physical
bounds across all samples: $\sigmalogm\in[0.03,0.65]$, $\delta_0\in(-\delta_1,5.5]$,
$\delta_1\in[0.2,2.75]$ and $\alpha\in[0.4,1.7]$. The characteristic mass
$\logmmin$ instead has a prior range that varies from cell to cell, because the
plausible mass range shifts by more than a decade across the samples. Each cell's range is set from a preliminary run over a deliberately wide range, so that it contains the whole posterior. Apart from $\sigmalogm$, which reaches both prior bounds in some cells, the shared-HOD posteriors lie well inside the prior ranges of $\logmmin$, $\logmone$ and $\alpha$. The posterior of $\logmzero$ follows its prior wherever the cut-off is far enough below $M_{\rm min}$ to have no effect on the occupation. 

For each cell we first draw parameter sets by Latin-hypercube sampling
\citep{mckayComparisonThreeMethods1979} and simulate both fields. The posterior occupies a small fraction of the prior volume, so we then concentrate the training simulations where it lies by truncated sequential neural posterior estimation \citep{deistlerTruncatedProposalsScalable2022}. Each round draws parameter sets uniformly within the high-posterior regions of the previous round's individual field and shared-HOD fits. The final round supplies \PaperNDesignRows{} simulations per cell. The fitted posteriors place at most \PaperTruncationMax{} per cent of their mass outside the final region, so the truncation does not significantly affect them. We discard parameter sets whose expected number density lies outside
$0.05$--$20$ times the observed value, or that produce too few galaxies to
evaluate the $k$NN statistic.
The effective prior is thus the uniform prior restricted to parameters that give a usable sample, which includes all regions near the posterior.

For the shared-HOD fit, each parameter draw $\theta$ is simulated in both
fields, with independent lightcones, HOD realisations and redshift-bin
assignments, and the two $120$-component summary statistics are concatenated into one
$240$-component vector. Each training example therefore describes two
independent fields populated by the same HOD. Each cell is thus fitted to COSMOS, to XMM--LSS and to both fields together.

\subsection{Checking the inference and the model}
\label{ssec:checks}
\label{ssec:calibration}
\label{ssec:ppc}

We test each fit in two ways. The first asks whether the posteriors have the correct coverage, so that on held-out simulations, whose true parameters are known, their credible intervals contain the truth at their nominal rate. Probability integral transform (PIT) \citep{taltsValidatingBayesianInference2018} and TARP coverage tests \citep{lemosSamplingBasedAccuracyTesting2023} on held-out simulations from the test lightcones show near-nominal coverage in all fits. The ranks of the true parameters among the posterior draws are close to uniform. All TARP coverage curves lie near the diagonal (Fig.~\ref{fig:tarp-calibration}). Repeating
every fit from a second training seed moves the posterior medians by typically
$\PaperMedianSeedShiftAll$ and at most $\PaperMaxSeedShiftAll$ times the two
runs' $68$ per cent half-widths added in quadrature.
Appendix~\ref{app:calibration} gives the full details.

The coverage tests validate the inference under the assumed model. A posterior can have perfect coverage on self-consistent simulations and still produce biased posteriors when applied to real data due to model misspecification \citep{wardRobustNeuralPosterior2022, modiSensitivityAnalysisSimulationBased2024}. 
That separate question is addressed by the posterior-predictive checks \citep{gelmanPosteriorPredictiveAssessment1996}. For each fit we simulate mock data vectors at parameter sets drawn
from its posterior and find where the observed vector falls among them. A
component, or a statistic block ($\wtheta$, RD-$k$NN, DD-$k$NN, density), is flagged when the observation lies further
from the predictive centre than $95$ per cent of the simulations.
Appendix~\ref{app:ppcdetail} gives the full method.

\subsection{Measuring the information gain}
\label{ssec:information}

We quantify the information gain from adding the $k$NN statistics by comparing each fit with the corresponding $\wtheta+\log_{10}\nden$ fit. The $\wtheta+\log_{10}\nden$ vector is an exact subset of the full vector,
so on average over data sets the ideal posterior cannot lose information when the $k$NN components are
added, although this need not hold for a single data set. We measure the gain by the entropy difference $\Delta H=H_{\rm short}-H_{\rm full}$ between the two five-dimensional posteriors, which accounts for the full shape, including degeneracies along which the $k$NN statistics can narrow some parameters and broaden others. The entropy of a posterior $q(\theta\,|\,\mathbf{x})$ is
\begin{equation}
H = -\int q(\theta\,|\,\mathbf{x})\,\ln q(\theta\,|\,\mathbf{x})\,{\rm d}\theta .
\label{eq:entropy}
\end{equation}
Under a uniform prior $\Delta H$ equals the difference between the Kullback--Leibler divergences of the two posteriors from the prior, so it measures the information that the $k$NN statistics add \citep[see][for a similar use to measure the information that rotation curves provide on halo properties]{yasinInformationHaloProperties2023}. For an interpretable scale we quote $e^{\Delta H}$, which we call the shrinkage of the posterior volume. When adding the $k$NN statistics rescales the posterior without changing its shape, $e^{\Delta H}$ is the factor by which the volume of any credible region shrinks: narrowing the interval of each of the five parameters by $20$ per cent, for example, gives $e^{\Delta H}=1.25^5\simeq3$. For posteriors of different shape it is the ratio of the volumes of uniform distributions with the same entropies. We estimate each entropy from posterior draws with the $k$-nearest-neighbour estimator of \citet{kozachenkoSampleEstimateEntropy1987}, after standardising the two sets of draws jointly.

The observed data are a single realisation, so their gain can differ from what the model predicts for data like them. Model misspecification can also make the posterior spuriously tight, although the posterior predictive checks of Sec.~\ref{ssec:hodconstraints} find discrepancy in only a few cells. We therefore compare the observed gain with that of simulated data. For each fit we repeat both inferences on up to \PaperNDeltaHMocks{} simulations from the test lightcones whose parameters lie in the $95$ per cent highest-density region of the observed full posterior, drawn with probability proportional to that posterior. We call these the reference mocks of the fit. Being drawn from the simulator, they measure what the $k$NN statistics add when the model is correct.

\section{Results}
\label{sec:results}

\subsection{HOD constraints}
\label{ssec:hodconstraints}

\begin{figure*}
\includegraphics[width=\textwidth]{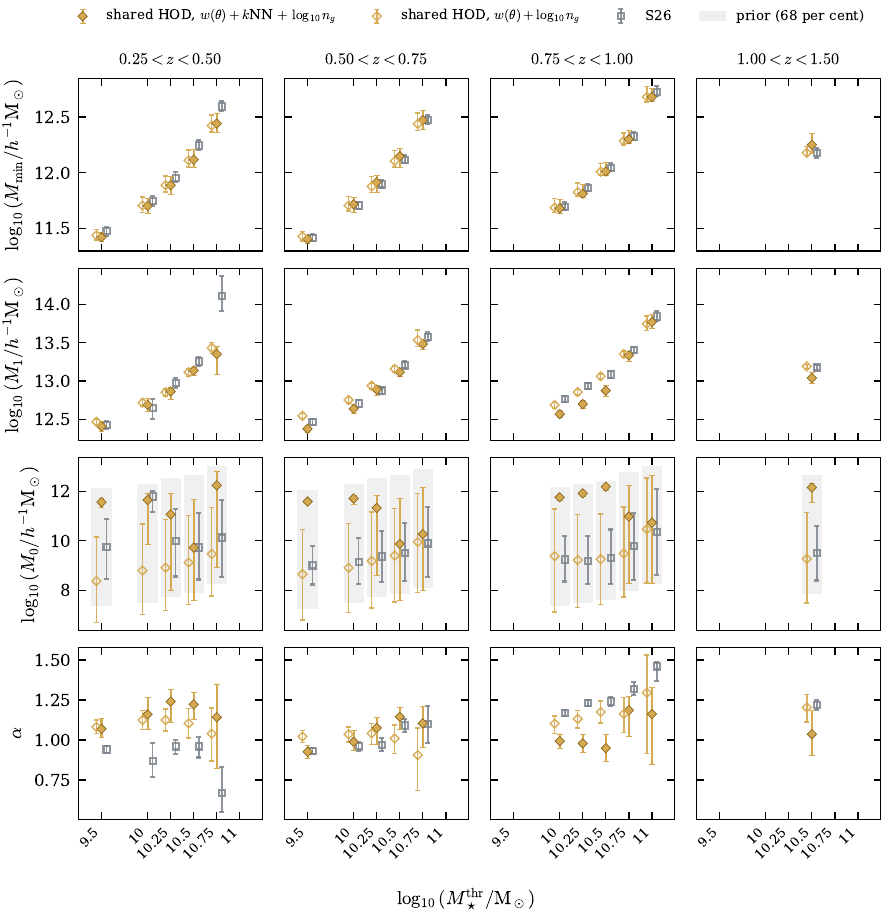}
\caption{HOD parameter trends with stellar-mass threshold, in redshift bins
(columns). Gold diamonds are the shared-HOD posteriors,
and open gold diamonds the same fit with $\wtheta+\log_{10}\nden$
alone; open
grey squares are the three-field results of the conventional analysis \citep[S26;][]{stylianouConnectionMassiveGalaxies2026}, described in Sec.~\ref{ssec:comparison}. Rows show the
characteristic mass $\logmmin$, the satellite normalisation $\logmone$, the satellite cut-off mass $\logmzero$ and the
satellite slope $\alpha$. Error bars are $68$ per cent intervals. Grey bands in the $\logmzero$ row mark the central $68$ per cent of each cell's prior, so bars that fill them are prior-dominated. Thresholds
within a redshift bin are nested and share galaxies, so neighbouring points
are correlated. The $k$NN statistics move mainly the satellite parameters, constraining $\logmzero$ tightly in the lowest-threshold cells.}
\label{fig:trends}
\end{figure*}

\begin{figure*}
\includegraphics[width=\textwidth]{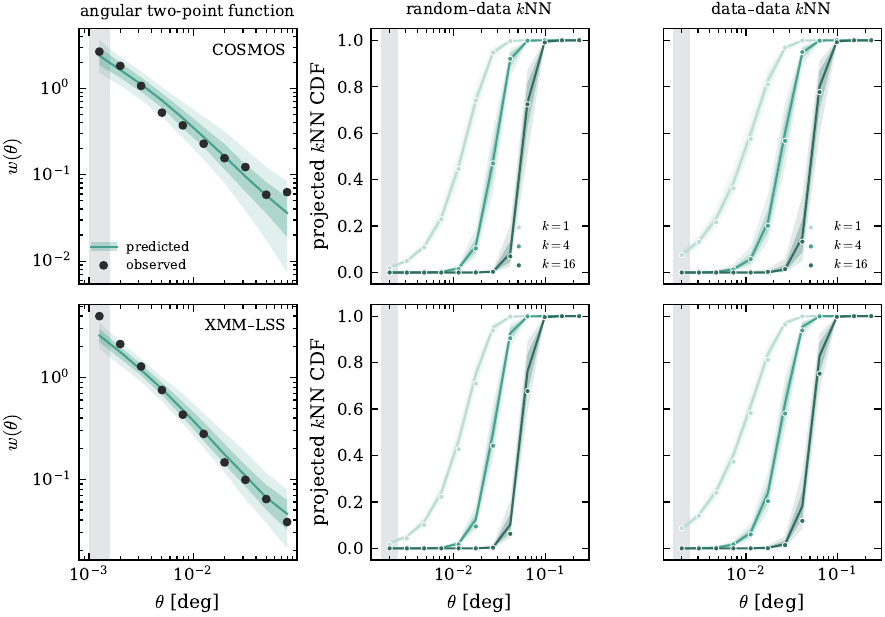}
\caption{Posterior-predictive bands for the representative cell
$0.50<z<0.75$, $\log_{10}M_\star>10.5$, for COSMOS (top) and XMM--LSS
(bottom), from $500$ forward simulations drawn from the shared-HOD posterior. Lines are the predictive medians with their $68$ and $95$ per cent ranges (dark and light bands), and points the observed measurements, coloured by $k$ in the $k$NN panels. \emph{Left:} the angular two-point function.
\emph{Centre and right:} the projected random--data and data--data $k$NN
cumulative distribution functions for $k=1,4,16$ (light to dark). Grey
bands mark the scales excluded from the fit.}
\label{fig:ppc}
\end{figure*}

Fig.~\ref{fig:trends} shows the shared-HOD fits with the $k$NN statistics against stellar-mass threshold and redshift, together with the same fits to $\wtheta+\log_{10}\nden$, along with the constraints from the conventional HOD analysis of S26 (Table~\ref{tab:results} also lists this work's constraints per cell). The $k$NN statistics pin down which haloes host satellites. In the lowest-threshold cells the fits including them measure the halo mass $M_0$ below which no satellites are hosted (third row), which $\wtheta+\log_{10}\nden$ and S26 leave broad. Through its degeneracy with $M_0$, the satellite slope $\alpha$ is then lower (bottom row), most clearly above $z=0.75$, where it falls below the S26 values. The characteristic halo masses agree with those of S26 to \PaperStylianouRMSOffsetAbs{}~dex rms.

The characteristic halo mass rises monotonically with the stellar mass threshold in every redshift bin (Fig.~\ref{fig:trends}, top row): the shared-fit medians run from $\logmmin=\PaperMminMedianMin$ at $\log_{10}M_\star>9.5$ to $\PaperMminMedianMax$ at $\log_{10}M_\star>11.0$, the expected consequence of a rising stellar-to-halo mass relation. It is measured to \PaperMminHalfWidthMin{}--\PaperMminHalfWidthMax{}~dex ($68$ per cent half-width) in all cells, being fixed by the number density together with the clustering amplitude. The satellite normalisation $\logmone$ tracks $\logmmin$ with a median offset of \PaperMoneMminOffsetMin{}--\PaperMoneMminOffsetMax{}~dex per cell. The satellite slope $\alpha$ has medians of \PaperAlphaMedianMin{}--\PaperAlphaMedianMax{}, close to unity. Both are lower where the $k$NN statistics measure the satellite cut-off (Sec.~\ref{sec:knn}), with $\alpha$ below unity in the \PaperNAlphaBelowUnity{} such cells at $0.50<z<1.00$. These two satellite parameters are also where our fits differ from S26, as Sec.~\ref{ssec:comparison} shows. Corner plots of the posteriors with and without the $k$NN statistics for all fits are available online.\footnote{\url{https://github.com/tariqyasin/galhalo-sbi}}

The occupation scatter $\sigmalogm$ is poorly constrained on its own and is not plotted. The data instead constrain its combination with $\logmmin$: at fixed number density, a broader central transition places centrals in more of the numerous haloes below $M_{\rm min}$, which a higher $M_{\rm min}$ compensates. Where the posterior extends to the prior bound $\sigmalogm=0.65$, as in most cells below $z=0.75$, the bound also truncates the upper tail of $\logmmin$.

The separate COSMOS and XMM--LSS posteriors agree within their combined $68$ per cent uncertainty in all five parameters in \PaperNFieldAgree{} of the \PaperNCells{} cells, and within \PaperMaxFieldShift{} times it in every cell (Table~\ref{tab:fieldwise-results}). Compared with the separate-field fits, the shared fit narrows $\logmone$ and $\alpha$ by the factor $1/\sqrt{2}\simeq0.71$ expected from two independent fields, and $\logmzero$ nearly as much, but barely narrows $\logmmin$ and $\sigmalogm$.

Fig.~\ref{fig:ppc} compares the measured statistics for one cell with the posterior-predictive bands of its shared-HOD fit, which contain all the measurements within their $95$ per cent range. Each component of the observed data lies within the range of the training simulations. Posterior-predictive tests of the components of each statistic together (Sec.~\ref{ssec:ppc}) flag \PaperPctNominalPPCFlags{} per cent of the shared-HOD tests and \PaperPctIndividualNominalPPCFlags{} per cent of the individual field tests (Appendix~\ref{app:ppcdetail}). Most flags come from the shared-HOD and XMM--LSS fits at $0.75<z<1.00$, $\log_{10}M_\star>10.25$, where the misfit lies at large $k$NN separations, while the others are isolated. The observed $\wtheta$ also lies slightly above the prediction throughout $0.75<z<1.00$, by $\simeq0.8$ standard deviations on average. The HOD therefore describes these samples less well than the others, although the evidence for misspecification is not strong given the large number of fits tested.

\subsection{Information from the nearest-neighbour statistics}
\label{sec:knn}

\begin{figure}
\includegraphics[width=\columnwidth]{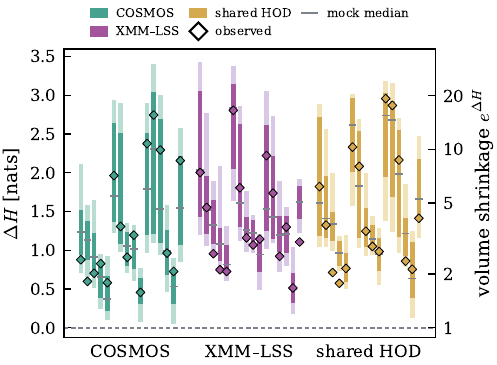}
\caption{Tightening of the posterior when the $k$NN statistics are added, measured by the information gain $\Delta H$, for each COSMOS, XMM--LSS and shared-HOD fit, ordered within each group by redshift and then stellar-mass threshold. Diamonds are the observed values. Bars show the $68$ (dark) and $90$ (light) per cent ranges, and dashes the median, of $\Delta H$ over the mocks for each fit. The right axis gives $e^{\Delta H}$, the factor by which the posterior volume shrinks when the $k$NN statistics are added, assuming that only the scale of the posterior changes and not its shape (Sec.~\ref{ssec:information}).}
\label{fig:information}
\end{figure}

\begin{figure*}
\includegraphics[width=\textwidth]{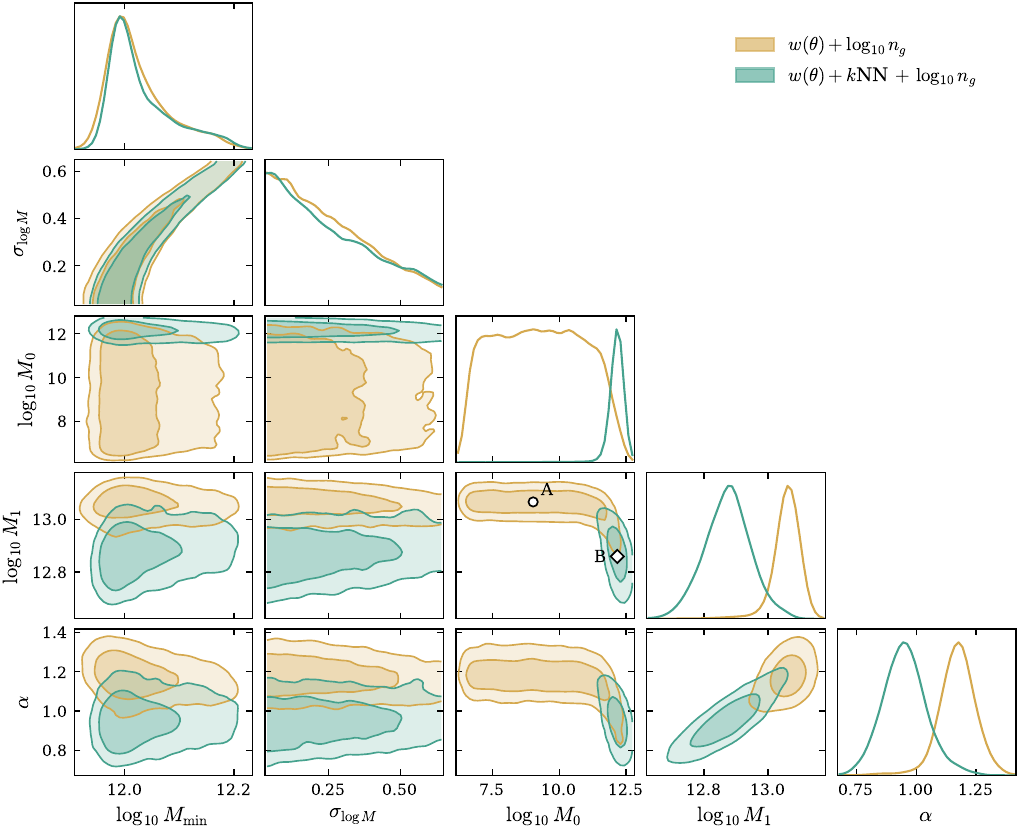}
\caption{Shared-HOD posterior for the cell $0.75<z<1.00$, $\log_{10}M_\star>10.5$, from $\wtheta+\log_{10}\nden$ (gold) and with the $k$NN statistics (teal). Contours enclose $68$ and $95$ per cent of the posterior mass, and diagonal panels show the one-dimensional marginals. In the $\logmzero$--$\logmone$ panel, A (circle) is the median of the $\wtheta+\log_{10}\nden$ posterior in the low-$M_0$ region and B (diamond) the median of the $k$NN posterior. Halo masses are in $h^{-1}\mathrm{M}_\odot$. The $k$NN statistics measure $\logmzero$, which $\wtheta+\log_{10}\nden$ leave close to its prior, and so favour lower $\logmone$ and $\alpha$.}
\label{fig:corner-tail}
\end{figure*}

Adding the $k$NN statistics shrinks the posterior volume in all fits (Fig.~\ref{fig:information}), by median factors of \PaperVolumeFactorCosmos{}, \PaperVolumeFactorXmm{} and \PaperVolumeFactorJoint{} in the COSMOS, XMM--LSS and shared-HOD fits and by between \PaperVolumeFactorMin{} and \PaperVolumeFactorMax{} across all fits. The shrinkage is $e^{\Delta H}$, with $\Delta H$ the entropy difference between the $\wtheta+\log_{10}\nden$ and full posteriors. Among the reference mocks of each fit---simulations from the test lightcones drawn from its observed posterior---the observed gain lies at a median percentile of \PaperDeltaHPercentileMedian{} across all fits and is thus typical of the model overall.

Most of the gain is in the satellite cut-off mass $M_0$. With the $k$NN statistics $\logmzero$ is measured to \PaperTailMzeroHwMin--\PaperTailMzeroHwMax~dex in the lowest-threshold cells, where it lies close to $\logmmin$ and $\simeq0.8$~dex below $\logmone$ (Fig.~\ref{fig:corner-tail} shows one of them). For the shared-HOD fits these are the lowest one or two thresholds below $z=0.75$, the three lowest at $0.75<z<1.00$ and the single cell at $1.00<z<1.50$, where the constraint comes mainly from COSMOS. Under $\wtheta+\log_{10}\nden$ alone $\logmzero$ is unconstrained in all cells. This is because the satellite occupation is multiplied by the central occupation, which already suppresses satellites in haloes well below $M_{\rm min}$, so the cut-off has no effect while $M_0$ lies well below $M_{\rm min}$, where most of its prior volume lies. As $M_0$ approaches $M_1$, however, the $\wtheta+\log_{10}\nden$ posterior bends towards lower $\logmone$ and $\alpha$, in a tail with $\log_{10}(M_1/M_0)<1.5$ that holds \PaperTailMassShortMin--\PaperTailMassShortMax{} per cent of its mass. The $k$NN posterior shrinks into this tail. In \PaperNTailMixed{} further shared-HOD fits only part of the posterior moves into the tail, and the rest stays spread over low values of $\logmzero$ where the cut-off has no effect. In the remaining \PaperNTailPrior{} the posterior of $\logmzero$ stays close to the prior.

Within the $\wtheta+\log_{10}\nden$ posterior, the high-$M_0$ tail and the low-$M_0$ region, where the cut-off has no effect, predict similar angular clustering. They differ more in the fraction of galaxies with a close projected companion, which the data--data $k$NN distributions measure at $k\leq2$. To test this we simulate $200$ realisations in each of four cells at the median of the $\wtheta+\log_{10}\nden$ posterior in the low-$M_0$ region and at the median of the $k$NN posterior (points A and B in Fig.~\ref{fig:corner-tail}). For a single realisation $\wtheta+\log_{10}\nden$ separates A from B by \PaperBranchSepWnMin--\PaperBranchSepWnMax$\sigma$, compared to \PaperBranchSepDDMin--\PaperBranchSepDDMax$\sigma$ for the data--data $k$NN components at $k\leq2$ and the four smallest radii. On the data, $\wtheta+\log_{10}\nden$ disfavour B at the $\sim$2--3$\sigma$ level in all four cells, while the close-pair components disfavour A far more strongly. The $k$NN posterior lies between these preferences, and the tension may reflect the limits of the five-parameter occupation at small separations.

Measuring the cut-off also moves the other satellite parameters. In the tail $M_0$ is degenerate with $\logmone$ and $\alpha$, and hence measuring the cut-off lowers their medians and broadens their marginal intervals. These shifts of the satellite slope are typical of the reference simulations, and above $z=0.75$ they account for most of the difference from S26 (Sec.~\ref{ssec:comparison}). Where the cut-off is measured, satellites thus occupy only haloes above roughly the mass at which centrals appear, with a lower normalisation and a shallower slope than without the $k$NN statistics. Sec.~\ref{ssec:implications} compares this occupation with subhalo abundance matching.

\subsection{Comparison with a conventional HOD analysis}
\label{ssec:comparison}

S26 analysed the same fields, together with ECDF-S, with a conventional HOD pipeline. They model the $N(z)$-weighted angular two-point function through the Limber projection of a halo model, fit the three fields jointly by MCMC with a jackknife covariance, and adopt a Gaussian prior $\sigmalogm\sim\mathcal{N}(0.3,0.1)$. We compare our shared-HOD posteriors with their three-field posterior medians, converted from $\msun$ at $h=0.7$ to $h^{-1}\msun$ (Fig.~\ref{fig:trends}). Both analyses use virial halo mass.

The characteristic masses agree to $\PaperStylianouRMSOffsetAbs$~dex rms. The satellite normalisations agree in the median but scatter by $\PaperStylianouMoneRMSOffsetAbs$~dex rms, mostly at $0.25<z<0.50$, where $\logmone$ rises more steeply with threshold in S26. S26, like our $\wtheta+\log_{10}\nden$ fits, leave $\logmzero$ broad, with most of its probability well below the values the $k$NN statistics measure. The satellite slopes differ most: ours is steeper than that of S26 by a median of $\PaperStylianouAlphaOffsetZAAbs$ at $0.25<z<0.50$ and shallower by $\PaperStylianouAlphaOffsetHighZAbs$ above $z=0.75$. With $\wtheta+\log_{10}\nden$ alone, which S26 also fit, these offsets fall to $\PaperStylianouShortAlphaOffsetZAAbs$ and $\PaperStylianouShortAlphaOffsetHighZAbs$ (Fig.~\ref{fig:trends}, bottom row). Without the $k$NN statistics our slope thus varies little with redshift, while that of S26 rises. The $k$NN statistics account for most of the high-redshift difference by moving the posterior into the high-$M_0$ tail, where $\logmone$ and $\alpha$ are lower (Sec.~\ref{sec:knn}).

Several differences between the analyses can account for these offsets and for the narrower S26 intervals. S26 include a third field, which adds $3.3\,\mathrm{deg}^2$ to our $6\,\mathrm{deg}^2$. Their Gaussian prior on $\sigmalogm$ narrows $\logmmin$ through the degeneracy between the two. Our forward model also marginalises over sources of variance that their analytic model with a fixed $N(z)$ does not explicitly model, namely the photometric-redshift assignment of individual galaxies, the stochastic population of haloes and the variance between lightcones in $\wtheta$, which gives a more complete error budget. S26 include cosmic variance in the galaxy counts but use a jackknife covariance for $\wtheta$. At $0.25<z<0.50$ our COSMOS-only slopes are also closer to those of S26 than the XMM--LSS ones, which dominate the shared fit.

\section{Discussion}
\label{sec:discussion}

\subsection{Implications}
\label{ssec:implications}
\label{ssec:whyforward}

\begin{figure*}
\includegraphics[width=\textwidth]{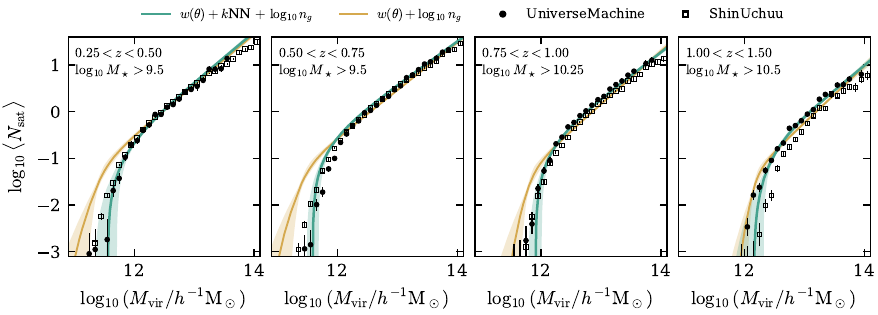}
\caption{Mean satellite occupation against host halo mass for one cell in each redshift bin. Lines and bands are the medians and $68$ per cent ranges of the shared-HOD posteriors from $\wtheta+\log_{10}\nden$ (gold) and with the $k$NN statistics (teal). Filled circles are the UniverseMachine COSMOS lightcones selected by stellar mass, and open squares a ShinUchuu catalogue at $z=1.03$ abundance-matched on $V_{\rm peak}$ without scatter. Both are cut to the number density of the cell and have Poisson error bars. With the $k$NN statistics the satellite occupation falls off steeply at low host mass, as in both subhalo-based models.}
\label{fig:nsat}
\end{figure*}

We have fitted a five-parameter halo occupation to COSMOS and XMM--LSS in \PaperNCells{} redshift and stellar-mass cells out to $z=1.5$, forward-modelling the survey mask, the photometric-redshift selection and the field-to-field variance at the catalogue level. The characteristic masses, their trends and $M_1/M_{\rm min}\simeq\PaperMoneMminRatioMin$--\PaperMoneMminRatioMax{} are close to those of a conventional analysis of the same catalogues (S26), whose intervals are narrower partly because our forward model propagates additional sources of variance. Adding the nearest-neighbour statistics shrinks the posterior volume in all fits, typically threefold, as much as the model predicts. Most of this information goes into the satellite cut-off mass $M_0$, which two-point analyses leave broad. In the lowest-threshold cells out to $z=1.5$ it lies close to $M_{\rm min}$ and $\simeq0.8$~dex below $M_1$, which gives new constraints on the satellite occupation at high redshift.

Two-point analyses commonly fix $\logmzero$, either to $M_{\rm min}$ \citep{andoAngularPowerSpectrum2018} or to the relation between cut-off and $M_1$ that \citet{conroyModelingLuminosityDependentGalaxy2006} found for subhaloes in $N$-body simulations \citep{harikaneEvolutionStellartoHaloMass2016, hatfieldEnvironmentHostHaloes2018, paquereauTracingGalaxyhaloConnection2025}. Both place the cut-off roughly $0.7$--$1$~dex below $M_1$ at our masses, which is where the $k$NN statistics find it. The $k$NN statistics thus measure from the data the cut-off that these analyses assume, consistent with satellites occupying haloes as subhaloes do in $N$-body simulations. The cumulative data--data $k$NN distribution at angle $\theta$ is the fraction of galaxies with at least $k$ neighbours within $\theta$ in the same redshift bin, which makes it the angular analogue of counts-in-cylinders around galaxies \citep{banerjeeNearestNeighbourDistributions2021}. Being cumulative, the $k$NN distributions also count neighbours closer than the smallest separation used for $\wtheta$ ($0.0016^{\circ}$). Part of the information gain may thus come from these separations rather than from clustering beyond the two-point function. Such count statistics add information on the satellite occupation beyond the projected correlation function, in mocks \citep{wangHowOptimallyConstrain2019} and in low-redshift spectroscopic samples \citep{reidConstrainingLRGHalo2009, pearlDESIOnePercentSurvey2024}. In SDSS at $z\simeq0.1$, adding counts-in-cylinders measures the cut-off and lowers $\logmone$ and $\alpha$ by $0.1$--$0.2$ \citep{wangEvidenceGalaxyAssembly2022}. We find the same shift out to $z=1.5$ in photometric fields.

Fig.~\ref{fig:nsat} compares the resulting satellite occupation with the UniverseMachine COSMOS lightcones \citep{behrooziUniverseMachineCorrelationGalaxy2019} selected by stellar mass to the cells' number densities and with a ShinUchuu catalogue \citep{ishiyamaUchuuSimulationsData2021} at $z=1.03$ abundance-matched on $V_{\rm peak}$, without scatter, to the same number densities, two models that place galaxies in simulated subhaloes. UniverseMachine is calibrated on galaxy clustering only at $z\lesssim0.5$, and the abundance matching uses no clustering data. In both models and in the tail-dominated $k$NN fits, $\langle N_{\rm sat}\rangle$ falls from one to $0.01$ over \PaperKnnRolloffMin--\PaperShamRolloffMax~dex in host mass, while the $\wtheta+\log_{10}\nden$ fits do not. Without the $k$NN statistics the satellite power law extends to hosts just above $M_{\rm min}$, whose centrals barely exceed the stellar-mass threshold. The $k$NN statistics instead cut the satellite occupation off close to $M_{\rm min}$, consistent with satellites being less massive than their centrals, as in subhalo abundance matching.

For a two-point fit, an estimated $N(z)$ with the Limber approximation
\citep[e.g.][]{couponGalaxyHaloConnectionJoint2015} applied to a projected
correlation function \citep[e.g.][]{zehaviGalaxyClusteringCompleted2011}, and an emulated halo model
\citep{zhaiAemulusProjectIII2019, nishimichiDarkQuestFast2019} remain the efficient choice. The catalogue-level simulator includes the survey mask and field-to-field variance in all summary statistics, as well as the photometric-redshift transfer function (Fig.~\ref{fig:transfer}). It requires $\sim10^6$ forward runs per cell but also predicts nearest-neighbour statistics, which have no analytic Limber form. Field-to-field variance is a significant source of uncertainty in fields of this size \citep{mosterCosmicVarianceCookbook2011}. Simulation-based inference also removes the need for a Gaussian likelihood, which is already awkward for a single COSMOS-sized field --- the few large-scale modes make
the $\wtheta$ bin distributions visibly skewed in our training simulations --- and
untenable for the bounded, saturating nearest-neighbour components
(Fig.~\ref{fig:ppc}).

\subsection{Caveats}
\label{ssec:caveats}

The transfer function assumes that the object PDFs are calibrated population
posteriors. On the spectroscopic subsets, the only place this can be tested,
they are mildly over-confident: after reweighting the subsets to the
photometric parents \citep{limaEstimatingRedshiftDistribution2008}, the central $68$ per cent intervals contain $55$ (COSMOS)
and $52$ (XMM--LSS) per cent of the spectroscopic redshifts (although those subsets are
not necessarily representative of the photometric samples). A
broader transfer function would dilute $\wtheta$ further (Fig.~\ref{fig:transfer}) and hence raise the inferred $\logmmin$.

The inferred occupations describe samples selected by \emph{observed}
stellar mass. Scatter between observed and intrinsic mass moves galaxies
across the threshold and changes the effective occupation, which the fitted
parameters partly absorb. The fitted occupations are thus not an intrinsic-mass HOD. A first-order estimate that includes only the redshift uncertainty puts the below-threshold contamination at $0.50<z<0.75$ between $\sim4$ and $\sim15$ per cent, rising with threshold and comparable to the redshift leakage. Modelling this generatively needs a joint stellar-mass--halo model, such as a conditional stellar mass function or abundance matching on subhaloes resolved below the current catalogue limit.

The cosmology is fixed at that of Uchuu, and the lightcones are carved
from a single $2\,h^{-1}$Gpc realisation, so the inferred masses are
conditional on that cosmology. Marginalising over cosmology is simple in principle but needs $N$-body simulations across a broad range of cosmologies down to the required halo masses \citep[see][]{mahonyCosmologicalConstraintsGalaxy2026}. Exploiting the full depth of the data also needs simulations that resolve lower-mass haloes. The public Uchuu catalogue we use contains only haloes above $M_{200c}=10^{11}\,h^{-1}\msun$, which limits us to thresholds of $\log_{10}(M_\star/\msun)\geq9.5$ while the galaxy catalogues extend to lower stellar masses.

Satellites are placed on an NFW profile with the concentration of their
host. Haloes need not follow this form. Baryonic effects, for example AGN feedback, can flatten their centres or reduce their concentration compared to N-body simulations
\citep{martizziCuspcoreTransformationsInduced2013, peiraniDensityProfileDark2017}. Weak lensing of HSC--XXL clusters also favours density profiles that differ
from NFW \citep{martin2025symbolic, martinSymbolicallyRegressingDark2026}.
A different satellite profile would change the clustering at the smallest
separations, and hence the satellite parameters. This includes the cut-off mass $M_0$, which close pairs set.

\subsection{Outlook}
\label{ssec:outlook}

The most immediate application of the method is to the large photometric samples of forthcoming surveys. \emph{Euclid} will deliver object $p(z)$ distributions for large samples of faint galaxies \citep{euclidcollaborationEuclidOverviewEuclid2025} and LSST comparably large photometric samples \citep{ivezicLSSTScienceDrivers2019}. These samples should allow measurement of the dependence of the occupation on halo properties other than mass (assembly bias), which the decorated HOD parametrises \citep{hearinIntroducingDecoratedHODs2016} and which count statistics detect in low-redshift spectroscopic samples \citep{wangEvidenceGalaxyAssembly2022, pearlDESIOnePercentSurvey2024}. Their deeper and denser parts should also constrain the occupation scatter $\sigmalogm$, which is broad under both summary statistics here.

Our method could also be applied to JWST deep fields, which pose the same problems at higher redshift in smaller areas. Halo occupations there have been fitted to the angular correlation function alone \citep{dalmassoAcceleratedEvolutionGalaxy2026}, together with the galaxy abundance \citep{paquereauTracingGalaxyhaloConnection2025} or with the UV luminosity function \citep{shuntovConstraintsEarlyUniverse2025}. Adding the $k$NN statistics could tighten these constraints.

The $k$NN statistics also extend naturally to cross-correlations between tracers. Measured from volume-filling random points, the joint $k$NN distributions of two tracers are sensitive to all connected $N$-point functions and detect cross-correlations between sparse samples where the two-point cross-correlation is dominated by noise \citep{banerjeeCosmologicalCrosscorrelationsNearest2021}. This suits populations split by colour or star formation rate, which are sparse in deep fields. One application is galactic conformity, the correlation of star formation between neighbouring galaxies beyond that expected from their halo masses. \citet{hatfieldEnvironmentalQuenchingGalactic2017} measured environmental quenching through the cross-correlation between massive galaxies and less massive star-forming galaxies, which is suppressed most strongly around passive massive galaxies. They modelled the quenching within the HOD, letting the probability that a satellite forms stars depend on its host halo and its distance from the central. Such models are hard to predict analytically for nearest-neighbour statistics but straightforward to simulate.

\section{Conclusion}
\label{sec:conclusions}

We have developed a catalogue-level, simulation-based inference of the
galaxy--halo connection in deep photometric fields. An HOD populates $N$-body lightcones and each mock galaxy is assigned a redshift bin through a transfer function built from the survey's object PDFs. This allows statistics that count individual neighbours, such as the $k$NN distributions, to be modelled in photometric fields. After the survey mask is applied, a neural posterior estimator learns the parameters from summary statistics measured exactly as on the data, with no likelihood assumed. Applied to COSMOS and
XMM--LSS in \PaperNCells{} redshift and stellar-mass cells over $0.25<z<1.5$,
all \PaperNIndividualFits{} individual field and \PaperNJointFits{} shared-HOD
fits pass coverage tests on held-out simulations. The model reproduces the observed summary statistics in most cells. Our main findings are:

\begin{enumerate}
\item The $k$NN statistics add information beyond $\wtheta+\log_{10}\nden$ in all fits, shrinking the posterior volume by a median factor of \PaperVolumeFactorJoint{} in the shared-HOD fits, consistent with the gain in mocks. The information is mainly on the satellite parameters: in the lowest-threshold cells the $k$NN statistics measure the satellite cut-off mass close to $M_{\rm min}$, mainly through galaxies with close companions, while $\wtheta+\log_{10}\nden$ alone barely constrain it.
\item The characteristic halo mass is measured to
\PaperMminHalfWidthMin{}--\PaperMminHalfWidthMax{}~dex per cell and rises
monotonically with stellar-mass threshold, with $M_1/M_{\rm min}\simeq\PaperMoneMminRatioMin{}$--\PaperMoneMminRatioMax{}, close to a conventional HOD analysis of the same fields. The satellite slopes differ most, mainly where the $k$NN statistics move the cut-off upwards.
\item The separate COSMOS and XMM--LSS fits give broadly consistent HOD parameters in all cells, as expected if the forward model captures the field-to-field variance. Fitting one HOD to both fields narrows $\logmone$ and $\alpha$ by the factor expected from two independent fields.
\end{enumerate}

Because the redshift assignment, the mask and all summary statistics are
built into one stochastic mock population, the framework can take more flexible
occupation or abundance-matching models, and summary statistics with no
analytic prediction, without changing the inference method. Applied to the photometric samples of \emph{Euclid} and LSST, it will afford precision constraints on the galaxy--halo connection across cosmic time.

\section*{Acknowledgements}
We thank Deaglan Bartlett, Harry Desmond, David Alonso and Richard Stiskalek for
useful conversations. We thank the Uchuu collaboration for making their
simulation products public.

NS, MJJ and TY acknowledge funding from a UKRI Frontiers Research Grant
[EP/X026639/1], which was selected by the ERC. MJJ and TY also acknowledge support from the Hintze Family Charitable
Foundation through the Oxford Hintze Centre for Astrophysical Surveys.

This work used the Glamdring Cluster hosted by the University of Oxford, and we
thank Jonathan Patterson for smoothly running it. It also used resources provided
by the Cambridge Service for Data Driven Discovery (CSD3) operated by the
University of Cambridge Research Computing Service (\url{www.csd3.cam.ac.uk}),
provided by Dell EMC and Intel using Tier-2 funding from the Engineering and
Physical Sciences Research Council (capital grant EP/P020259/1), and DiRAC
funding from the Science and Technology Facilities Council
(\url{www.dirac.ac.uk}).

ChatGPT \citep{openaiChatGPT2026} and Claude \citep{anthropicClaude2026} were used to assist with code development and manuscript preparation.

\section*{Data availability}
The COSMOS and XMM--LSS catalogues are public, and the hybrid
photometric-redshift PDFs are available from the authors of
\citet{hatfieldHybridPhotometricRedshifts2022}. The Uchuu simulation is available through the
Skies \& Universes database. Corner plots of the posteriors of all fits with and without the $k$NN statistics are available at \url{https://github.com/tariqyasin/galhalo-sbi}. The forward-modelling and inference code will be released in the same repository. The posterior samples, training simulations and other products underlying the inference will be made available on reasonable request to the corresponding author.

\bibliographystyle{mnras}
\bibliography{knn-sham}

\appendix
\section{Calibration and convergence}
\label{app:calibration}

This appendix tests the coverage of the fits on held-out simulations, their convergence in the number of training simulations and lightcones, and how far the networks learn the particular lightcones they are trained on. The fits are well calibrated and, with one exception, converged within the Monte Carlo error of a single fit.

\begin{figure*}
 \centering
 \includegraphics[width=\textwidth]{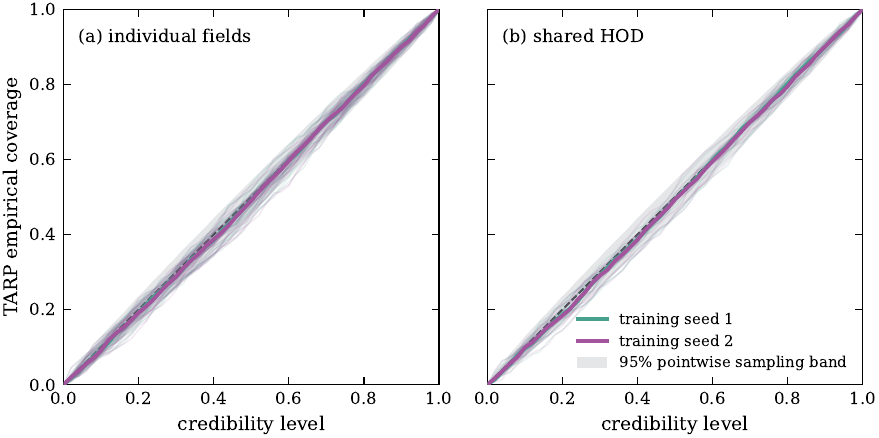}
 \caption{TARP empirical coverage against credibility level on the
 held-out simulations. \emph{(a)} the \PaperNIndividualFits{} individual field fits
 conditioned on the $120$-component summary statistic; \emph{(b)} the
 \PaperNJointFits{} shared-HOD fits conditioned on the $240$-component
 summary statistic. Thick lines are the medians over fits for the two training seeds (teal and purple), and faint lines the individual fits. The dashed diagonal is exact calibration and the grey band the
 pointwise $95$ per cent binomial interval for
 \PaperTarpTestCases{} held-out cases.}
 \label{fig:tarp-calibration}
\end{figure*}

We test the coverage of each fit on \PaperTarpTestCases{} held-out simulations from the test lightcones, using the rank probability integral transform (PIT) of \citet{taltsValidatingBayesianInference2018} and the tests of accuracy with random points (TARP) of \citet{lemosSamplingBasedAccuracyTesting2023}. All \PaperTarpCurves{} TARP coverage curves, from both training seeds of the \PaperNIndividualFits{} individual field and \PaperNJointFits{} shared-HOD fits, lie close to the diagonal (Fig.~\ref{fig:tarp-calibration}), departing from it by at most $\PaperTarpMaxDeparture$. The PIT ranks of the true parameters are consistent with uniform in all fits after a Benjamini--Hochberg correction for the number of tests. Fits from the two training seeds give posterior medians that agree to within $\PaperMaxSeedShiftAll$ times their combined $68$ per cent uncertainty, and widths that agree to within a factor of $1.25$ except in $\logmzero$. The reported posteriors pool the two seeds' ensembles.

\begin{figure}
\centering
\includegraphics[width=\columnwidth]{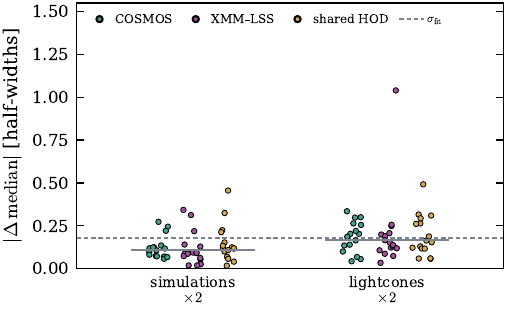}
\caption{Convergence of the data posteriors. Each point is the larger of the shifts of the posterior medians of $\logmone$ and $\alpha$ for one fit, in units of the mean half-width of the two posteriors compared, and grey bars mark the medians over all fits. \emph{Left:} the last doubling of each fit's training set. \emph{Right:} the last doubling of the training lightcones, from $720$ to $1440$, at $8.8\times10^4$ simulations. The dashed line is the scatter $\sigma_{\rm fit}$ of a single fit with $1.8\times10^5$ simulations.}
\label{fig:convergence}
\end{figure}

To test convergence we compare posteriors trained on different numbers of simulations and lightcones. Fits trained on disjoint sets of $1.8\times10^5$ simulations give medians of $\logmone$ and $\alpha$ that scatter by $\sigma_{\rm fit}\simeq\PaperSigmaFitMOne$ and $\PaperSigmaFitAlpha$ half-widths of their $68$ per cent intervals, which sets the Monte Carlo error of a single fit. Doubling the training set or the number of training lightcones, or refitting on disjoint halves of the lightcones, moves these medians by amounts consistent with $\sigma_{\rm fit}$ (Fig.~\ref{fig:convergence}). The shifts decrease as the number of training lightcones grows. Where the $k$NN statistics measure $\logmzero$, its median moves by at most $0.13$~dex over the last doublings and between the disjoint halves, although in one fit its width differs by more than a factor of two between the halves. These steps also barely change the held-out gain, the rise in mean log posterior density at the true parameters of held-out simulations when the $k$NN statistics are added. The exception is the XMM--LSS fit at $0.75<z<1.00$, $\log_{10}M_\star>10.25$, which also deviates from its posterior-predictive simulations and whose $\logmone$ and $\alpha$ are uncertain at the level of one half-width.

\section{Posterior-predictive checks}
\label{app:ppcdetail}

\begin{figure*}
\includegraphics[width=\textwidth]{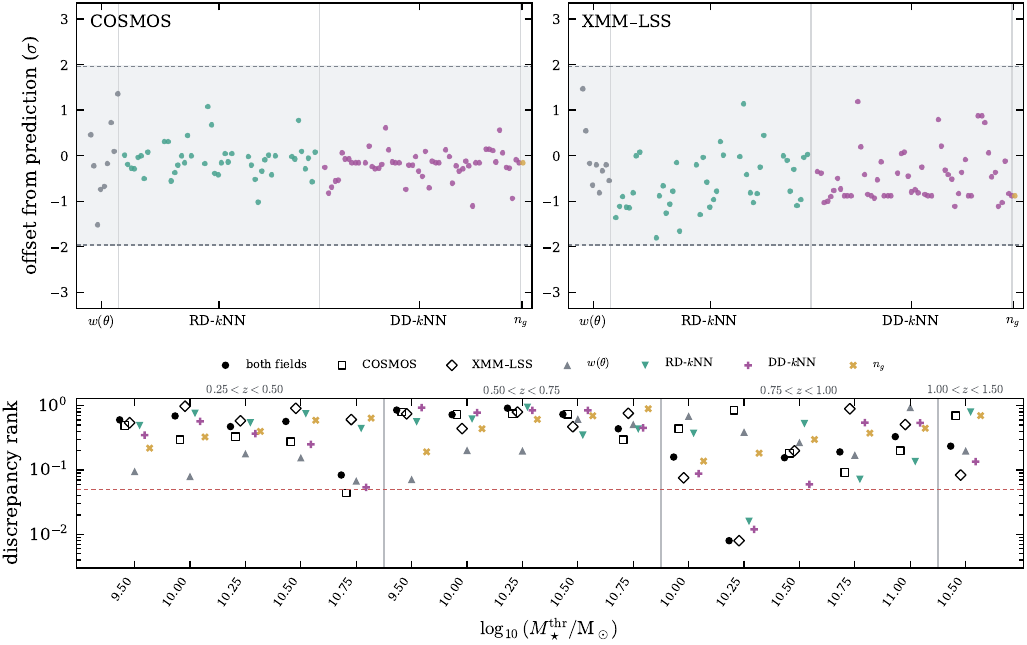}
\caption{Posterior-predictive checks of the shared-HOD fits. \emph{Top:}
offset of each observed data point from its posterior-predictive distribution,
in equivalent Gaussian standard deviations, for COSMOS (left) and XMM--LSS
(right) in the cell $0.50<z<0.75$, $\log_{10}M_\star>10.5$, grouped into
$\wtheta$ (grey), RD-$k$NN (teal), DD-$k$NN (purple) and $n_g$ (gold). The
shaded band is the $95$ per cent interval. \emph{Bottom:} for each cell, the median over random splits of the discrepancy rank of Eq.~\eqref{eq:ppcrank} (the fraction of simulations further from the prediction
than the data) when the data points are tested together, for both fields
combined (filled black circles), each field (open black symbols) and each statistic (colours as above). The dashed line marks $0.05$, roughly a $2\sigma$ discrepancy.}
\label{fig:ppccells}
\end{figure*}

We assess the adequacy of our model in reproducing the data using posterior-predictive checks \citep{gelmanPosteriorPredictiveAssessment1996}. For each fit, $500$
parameter sets drawn from the posterior are simulated and
summarised exactly as the training simulations were. The observed vector is
then compared to this predictive distribution at two levels.

Each component of the data vector is ranked within its $500$ predictive values
and the rank mapped to a Gaussian score. These scores localise a discrepancy
but do not measure joint significance as the components are strongly correlated. In the cell of Fig.~\ref{fig:ppccells} (top) no component in either field lies outside its $95$ per cent interval. Tied values, at 0 or 1 of the $k$NN CDFs, share the average of the ranks they span.

To measure whether the whole data vector is an outlier, we measure how far the observation sits from the predictive median using the
squared Mahalanobis distance
$d^2(\mathbf{x})=(\mathbf{x}-\mathbf{m})^{\mathsf T}\mathbf{C}^{-1}(\mathbf{x}-\mathbf{m})$,
with $\mathbf{C}$ a Ledoit--Wolf shrinkage covariance
\citep{ledoitWellconditionedEstimatorLargedimensional2004}, which is needed
because a $240\times240$ covariance estimated from a few hundred draws is
otherwise singular. This is the $\chi^2$ discrepancy of
\citet{gelmanPosteriorPredictiveAssessment1996} with the full covariance in
place of its diagonal. We evaluate $d^2$ for the whole vector, for each field, and for each statistic
block ($\wtheta$, RD-$k$NN, DD-$k$NN, density): seven tests per cell, and
\PaperNPPCBlockTests{} across the grid.

Estimating $\mathbf{C}$ and $\mathbf{m}$ from the same draws that are then
ranked against them flatters the model, because those draws helped define the
centre and scale they are measured against.
We therefore cross-fit. The draws
are split in half at random; $\mathbf{m}$ and $\mathbf{C}$ are estimated on one
half and $d^2$ evaluated on the other, and the two halves are then exchanged.
Each fold returns a \emph{discrepancy rank}, the fraction of the
$N_{\rm test}$ held-out draws $\mathbf{x}_j$ whose $d^2$ equals or exceeds the
observed $d^2$,
\begin{equation}
r \;=\; \frac{1+\sum_{j}\mathbf{1}\!\left[\,d^2(\mathbf{x}_j)\ge d^2(\mathbf{x}_{\rm obs})\,\right]}{N_{\rm test}+1},
\label{eq:ppcrank}
\end{equation}
so a small $r$ means the observation is further from the predictive centre
than almost all of the model's own realisations. We repeat the split $100$ times and quote the median of the resulting $200$ ranks. A cell is flagged when a block's median rank falls below
$0.05$. Fig.~\ref{fig:ppccells} (bottom) shows these median ranks for all cells.

The posterior is itself conditioned on the observed vector, which pulls the posterior-predictive ranks towards the middle of their range \citep{bayarriValuesCompositeNull2000, robinsAsymptoticDistributionValues2000}. We therefore expect fewer than $5$ per cent of tests to be flagged under a correct model, although we have not calibrated this rate. We use the flags to identify potential discrepancies rather than as formal significance tests.

With the full angular range used by S26, which includes the innermost $\wtheta$ bin ($0.001^{\circ}<\theta<0.0016^{\circ}$) and the smallest $k$NN scale, the posterior-predictive checks fail at the smallest separations. The observed first-bin $\wtheta$ lies above the predictive median in all $16$ XMM--LSS cells, by more than $1.8$ standard deviations in $13$ of them, and less consistently in COSMOS. The disagreement may arise because the occupation model is inadequate at these separations, where the one-halo term depends on the satellite distribution within haloes, or because blending and deblending in the ground-based photometry alter the close-pair counts at $3.6$--$5.8$~arcsec.

\section{Per-cell posteriors}
\label{app:posterior}

Tables~\ref{tab:results} and~\ref{tab:fieldwise-results} give the
per-cell shared-HOD and individual field posteriors
(Sec.~\ref{ssec:hodconstraints}).

\begin{table*}
\centering
\caption{Shared-HOD posteriors for the sixteen matched cells: medians and central 68 per cent intervals for the five Zheng parameters, from one occupation fitted to the concatenated COSMOS and XMM--LSS summary statistics. Halo masses are in $h^{-1}\mathrm{M}_\odot$ and priors are uniform (Table~\ref{tab:hod}). $\sigma_{\log M}$ is broad in every cell, and $\log_{10}M_0$ is broad except where the posterior moves into the high-$M_0$ tail (Sec.~\ref{ssec:hodconstraints}). Thresholds within a redshift bin are nested and correlated.}
\label{tab:results}
\begin{tabular}{llccccc}
\hline
$z$ range & $\log_{10}M_\star^{\rm thr}$ & $\log_{10}M_{\rm min}$ & $\sigma_{\log M}$ & $\log_{10}M_0$ & $\log_{10}M_1$ & $\alpha$ \\
\hline
0.25--0.50 & 9.50 & $11.42^{+0.04}_{-0.04}$ & $0.40^{+0.18}_{-0.25}$ & $11.56^{+0.14}_{-0.22}$ & $12.41^{+0.07}_{-0.06}$ & $1.07^{+0.06}_{-0.05}$ \\
0.25--0.50 & 10.00 & $11.70^{+0.07}_{-0.07}$ & $0.41^{+0.18}_{-0.25}$ & $11.65^{+0.26}_{-1.78}$ & $12.69^{+0.08}_{-0.09}$ & $1.16^{+0.11}_{-0.09}$ \\
0.25--0.50 & 10.25 & $11.89^{+0.08}_{-0.08}$ & $0.44^{+0.16}_{-0.25}$ & $11.06^{+0.86}_{-3.05}$ & $12.86^{+0.05}_{-0.10}$ & $1.24^{+0.08}_{-0.13}$ \\
0.25--0.50 & 10.50 & $12.12^{+0.09}_{-0.07}$ & $0.40^{+0.18}_{-0.24}$ & $9.72^{+1.93}_{-2.14}$ & $13.14^{+0.05}_{-0.06}$ & $1.22^{+0.08}_{-0.09}$ \\
0.25--0.50 & 10.75 & $12.44^{+0.10}_{-0.08}$ & $0.42^{+0.18}_{-0.24}$ & $12.24^{+0.58}_{-3.29}$ & $13.35^{+0.11}_{-0.26}$ & $1.14^{+0.21}_{-0.32}$ \\
0.50--0.75 & 9.50 & $11.40^{+0.04}_{-0.03}$ & $0.43^{+0.16}_{-0.25}$ & $11.58^{+0.09}_{-0.12}$ & $12.37^{+0.05}_{-0.05}$ & $0.93^{+0.04}_{-0.04}$ \\
0.50--0.75 & 10.00 & $11.72^{+0.06}_{-0.07}$ & $0.44^{+0.16}_{-0.25}$ & $11.71^{+0.14}_{-0.25}$ & $12.64^{+0.06}_{-0.06}$ & $0.99^{+0.07}_{-0.06}$ \\
0.50--0.75 & 10.25 & $11.91^{+0.06}_{-0.09}$ & $0.49^{+0.13}_{-0.26}$ & $11.32^{+0.51}_{-2.73}$ & $12.89^{+0.05}_{-0.08}$ & $1.08^{+0.07}_{-0.10}$ \\
0.50--0.75 & 10.50 & $12.15^{+0.07}_{-0.10}$ & $0.51^{+0.12}_{-0.25}$ & $9.87^{+1.84}_{-2.28}$ & $13.12^{+0.04}_{-0.05}$ & $1.15^{+0.06}_{-0.08}$ \\
0.50--0.75 & 10.75 & $12.47^{+0.09}_{-0.09}$ & $0.44^{+0.16}_{-0.25}$ & $10.27^{+1.88}_{-2.29}$ & $13.48^{+0.06}_{-0.07}$ & $1.10^{+0.10}_{-0.15}$ \\
0.75--1.00 & 10.00 & $11.68^{+0.08}_{-0.04}$ & $0.29^{+0.22}_{-0.19}$ & $11.76^{+0.09}_{-0.12}$ & $12.57^{+0.04}_{-0.04}$ & $0.99^{+0.05}_{-0.04}$ \\
0.75--1.00 & 10.25 & $11.81^{+0.08}_{-0.03}$ & $0.24^{+0.23}_{-0.15}$ & $11.91^{+0.10}_{-0.13}$ & $12.70^{+0.05}_{-0.05}$ & $0.98^{+0.06}_{-0.06}$ \\
0.75--1.00 & 10.50 & $12.01^{+0.08}_{-0.03}$ & $0.22^{+0.23}_{-0.14}$ & $12.18^{+0.11}_{-0.15}$ & $12.87^{+0.07}_{-0.07}$ & $0.95^{+0.09}_{-0.08}$ \\
0.75--1.00 & 10.75 & $12.30^{+0.08}_{-0.03}$ & $0.24^{+0.20}_{-0.14}$ & $10.98^{+1.27}_{-2.68}$ & $13.34^{+0.04}_{-0.08}$ & $1.19^{+0.08}_{-0.16}$ \\
0.75--1.00 & 11.00 & $12.68^{+0.08}_{-0.04}$ & $0.22^{+0.20}_{-0.13}$ & $10.73^{+1.89}_{-2.44}$ & $13.77^{+0.10}_{-0.08}$ & $1.16^{+0.17}_{-0.31}$ \\
1.00--1.50 & 10.50 & $12.25^{+0.10}_{-0.08}$ & $0.40^{+0.17}_{-0.22}$ & $12.15^{+0.18}_{-0.59}$ & $13.04^{+0.08}_{-0.07}$ & $1.04^{+0.15}_{-0.13}$ \\
\hline
\end{tabular}
\end{table*}

\begin{table*}
\centering
\caption{Separate-field posteriors for the matched cells: medians and central 68 per cent intervals of $\log_{10}M_{\rm min}$, $\log_{10}M_0$, $\log_{10}M_1$ and $\alpha$ from the independent COSMOS (C) and XMM--LSS (X) $120$-component fits. $\sigma_{\log M}$, which is broad in every fit, is given in the released machine-readable products. Nested thresholds are correlated.}
\label{tab:fieldwise-results}\label{lastpage}
\begin{tabular}{llcccccccc}
\hline
$z$ range & $\log_{10}M_\star^{\rm thr}$ & $\log_{10}M_{\rm min,C}$ & $\log_{10}M_{\rm min,X}$ & $\log_{10}M_{0,{\rm C}}$ & $\log_{10}M_{0,{\rm X}}$ & $\log_{10}M_{1,{\rm C}}$ & $\log_{10}M_{1,{\rm X}}$ & $\alpha_{\rm C}$ & $\alpha_{\rm X}$ \\
\hline
0.25--0.50 & 9.50 & $11.30^{+0.05}_{-0.05}$ & $11.50^{+0.05}_{-0.05}$ & $10.41^{+1.10}_{-3.14}$ & $11.67^{+0.17}_{-0.30}$ & $12.44^{+0.07}_{-0.13}$ & $12.44^{+0.09}_{-0.08}$ & $1.12^{+0.07}_{-0.12}$ & $1.08^{+0.09}_{-0.07}$ \\
0.25--0.50 & 10.00 & $11.62^{+0.07}_{-0.06}$ & $11.76^{+0.08}_{-0.07}$ & $9.58^{+1.95}_{-2.38}$ & $11.70^{+0.30}_{-2.47}$ & $12.75^{+0.07}_{-0.09}$ & $12.70^{+0.10}_{-0.11}$ & $1.19^{+0.09}_{-0.11}$ & $1.18^{+0.13}_{-0.12}$ \\
0.25--0.50 & 10.25 & $11.80^{+0.08}_{-0.07}$ & $11.94^{+0.08}_{-0.08}$ & $10.72^{+1.38}_{-3.03}$ & $10.88^{+1.06}_{-2.97}$ & $12.84^{+0.08}_{-0.18}$ & $12.88^{+0.06}_{-0.10}$ & $1.21^{+0.13}_{-0.23}$ & $1.26^{+0.09}_{-0.14}$ \\
0.25--0.50 & 10.50 & $12.06^{+0.09}_{-0.07}$ & $12.16^{+0.09}_{-0.08}$ & $9.51^{+1.90}_{-1.95}$ & $10.62^{+1.56}_{-2.73}$ & $13.19^{+0.08}_{-0.09}$ & $13.11^{+0.06}_{-0.11}$ & $1.12^{+0.13}_{-0.13}$ & $1.25^{+0.11}_{-0.16}$ \\
0.25--0.50 & 10.75 & $12.37^{+0.10}_{-0.07}$ & $12.48^{+0.09}_{-0.09}$ & $11.69^{+1.21}_{-3.20}$ & $11.31^{+1.36}_{-3.11}$ & $13.52^{+0.17}_{-0.25}$ & $13.35^{+0.09}_{-0.20}$ & $1.11^{+0.32}_{-0.42}$ & $1.21^{+0.16}_{-0.28}$ \\
0.50--0.75 & 9.50 & $11.36^{+0.04}_{-0.04}$ & $11.42^{+0.04}_{-0.04}$ & $11.48^{+0.17}_{-0.43}$ & $11.64^{+0.10}_{-0.13}$ & $12.31^{+0.11}_{-0.09}$ & $12.39^{+0.06}_{-0.06}$ & $0.95^{+0.10}_{-0.07}$ & $0.93^{+0.05}_{-0.05}$ \\
0.50--0.75 & 10.00 & $11.70^{+0.07}_{-0.07}$ & $11.73^{+0.06}_{-0.08}$ & $11.63^{+0.30}_{-2.41}$ & $11.53^{+0.26}_{-1.92}$ & $12.62^{+0.11}_{-0.14}$ & $12.70^{+0.08}_{-0.08}$ & $1.01^{+0.13}_{-0.13}$ & $1.06^{+0.09}_{-0.09}$ \\
0.50--0.75 & 10.25 & $11.86^{+0.09}_{-0.07}$ & $11.92^{+0.07}_{-0.09}$ & $10.30^{+1.58}_{-2.75}$ & $10.29^{+1.41}_{-2.71}$ & $12.92^{+0.06}_{-0.13}$ & $12.90^{+0.04}_{-0.07}$ & $1.06^{+0.08}_{-0.15}$ & $1.11^{+0.06}_{-0.10}$ \\
0.50--0.75 & 10.50 & $12.08^{+0.09}_{-0.08}$ & $12.15^{+0.08}_{-0.10}$ & $9.78^{+2.06}_{-2.23}$ & $9.83^{+1.86}_{-2.21}$ & $13.16^{+0.07}_{-0.09}$ & $13.12^{+0.05}_{-0.06}$ & $1.16^{+0.11}_{-0.14}$ & $1.14^{+0.07}_{-0.09}$ \\
0.50--0.75 & 10.75 & $12.42^{+0.10}_{-0.07}$ & $12.46^{+0.09}_{-0.08}$ & $9.95^{+1.98}_{-2.07}$ & $10.17^{+1.95}_{-2.20}$ & $13.60^{+0.28}_{-0.14}$ & $13.47^{+0.06}_{-0.08}$ & $0.91^{+0.23}_{-0.29}$ & $1.12^{+0.12}_{-0.16}$ \\
0.75--1.00 & 10.00 & $11.66^{+0.08}_{-0.05}$ & $11.74^{+0.08}_{-0.07}$ & $11.76^{+0.15}_{-0.31}$ & $11.61^{+0.17}_{-0.55}$ & $12.51^{+0.10}_{-0.09}$ & $12.66^{+0.07}_{-0.06}$ & $0.98^{+0.11}_{-0.08}$ & $1.05^{+0.08}_{-0.06}$ \\
0.75--1.00 & 10.25 & $11.84^{+0.09}_{-0.06}$ & $11.84^{+0.09}_{-0.04}$ & $12.10^{+0.10}_{-0.14}$ & $11.69^{+0.21}_{-1.65}$ & $12.57^{+0.09}_{-0.07}$ & $12.81^{+0.07}_{-0.07}$ & $0.88^{+0.09}_{-0.07}$ & $1.06^{+0.09}_{-0.08}$ \\
0.75--1.00 & 10.50 & $12.01^{+0.09}_{-0.05}$ & $12.08^{+0.11}_{-0.06}$ & $12.30^{+0.11}_{-0.19}$ & $11.29^{+0.78}_{-3.10}$ & $12.73^{+0.12}_{-0.10}$ & $13.07^{+0.05}_{-0.09}$ & $0.87^{+0.14}_{-0.11}$ & $1.16^{+0.08}_{-0.14}$ \\
0.75--1.00 & 10.75 & $12.29^{+0.09}_{-0.05}$ & $12.32^{+0.09}_{-0.05}$ & $11.53^{+0.97}_{-3.08}$ & $9.68^{+1.93}_{-1.89}$ & $13.25^{+0.08}_{-0.20}$ & $13.38^{+0.04}_{-0.05}$ & $1.09^{+0.17}_{-0.35}$ & $1.20^{+0.08}_{-0.10}$ \\
0.75--1.00 & 11.00 & $12.70^{+0.11}_{-0.06}$ & $12.70^{+0.09}_{-0.05}$ & $10.77^{+1.95}_{-2.52}$ & $9.99^{+1.99}_{-1.90}$ & $13.65^{+0.14}_{-0.12}$ & $14.00^{+0.50}_{-0.19}$ & $1.10^{+0.26}_{-0.39}$ & $0.91^{+0.29}_{-0.34}$ \\
1.00--1.50 & 10.50 & $12.23^{+0.11}_{-0.07}$ & $12.26^{+0.10}_{-0.08}$ & $12.45^{+0.09}_{-0.19}$ & $10.12^{+1.68}_{-2.28}$ & $12.86^{+0.14}_{-0.12}$ & $13.15^{+0.03}_{-0.04}$ & $0.69^{+0.22}_{-0.15}$ & $1.26^{+0.07}_{-0.09}$ \\
\hline
\end{tabular}
\end{table*}

\bsp

\end{document}